\pdfoutput=1
\documentclass[5p,twocolumn]{elsarticle}

\usepackage[T1]{fontenc}
\usepackage[utf8]{inputenc}
\usepackage{lmodern}
\usepackage{amsmath,amssymb}
\usepackage{bm}
\usepackage{graphicx}
\usepackage{xcolor}
\usepackage{booktabs}
\usepackage{multirow}
\usepackage{url}
\usepackage{algorithm}
\usepackage[noend]{algpseudocode}
\usepackage[colorlinks=true,linkcolor=blue!50!black,citecolor=blue!50!black,urlcolor=blue!50!black,
pdftitle={Memory-efficient orbital initialisation and restart verification for magnetic plane-wave DFT+U supercells},
  pdfauthor={Muhammad Arief Mulyana, Daffa Syafiq Shiddiq, Budi Adiperdana, Risdiana}]{hyperref}

\makeatletter
\def\ps@pprintTitle{\let\@oddhead\@empty\let\@evenhead\@empty
  \def\@oddfoot{\reset@font\hfil\thepage\hfil}\let\@evenfoot\@oddfoot}
\makeatother
\biboptions{sort&compress}
\newcommand{\muB}{\mu_{\mathrm{B}}}
\newcommand{\eF}{\varepsilon_{\mathrm{F}}}
\newcommand{\Ecut}{E_{\mathrm{cut}}}
\newcommand{\up}{{\uparrow}}
\newcommand{\dn}{{\downarrow}}
\newcommand{\Tr}{\operatorname{Tr}}
\newcommand{\erfc}{\operatorname{erfc}}
\newcommand{\dd}{\mathrm{d}}
\newcommand{\bk}{\mathbf{k}}
\newcommand{\br}{\mathbf{r}}
\newcommand{\bG}{\mathbf{G}}
\newcommand{\nmat}{\mathsf{n}}
\newcommand{\nks}{n_k^{\sigma}}
\newcommand{\NPW}{N_{\mathrm{PW}}}
\newcommand{\NFFT}{N_{\mathrm{FFT}}}
\newcommand{\Nb}{N_{\mathrm{b}}}

\newcommand{\eccochem}{Eu$_{1.85}$Ce$_{0.15}$CuO$_4$}

\newcommand{\code}[1]{\path{#1}}
\makeatletter
\g@addto@macro\UrlBreaks{\do\_\do\-\do\.}
\makeatother
\begin{document}

\begin{frontmatter}

\title{Memory-efficient orbital initialisation and restart verification for magnetic plane-wave \texorpdfstring{DFT+$U$}{DFT+U} supercells}

\author[1]{Muhammad Arief Mulyana\fnref{fn1}}
\author[1]{Daffa Syafiq Shiddiq\fnref{fn2}}
\author[1]{Budi Adiperdana\corref{cor1}\fnref{fn3}}
\ead{budi.adiperdana@phys.unpad.ac.id}
\author[1]{Risdiana\fnref{fn4}}

\cortext[cor1]{Corresponding author.}
\fntext[fn1]{ORCID: \url{https://orcid.org/0009-0004-6211-3876}}
\fntext[fn2]{ORCID: \url{https://orcid.org/0009-0000-0261-9315}}
\fntext[fn3]{ORCID: \url{https://orcid.org/0000-0001-8393-6282}}
\fntext[fn4]{ORCID: \url{https://orcid.org/0000-0002-9746-165X}}

\affiliation[1]{organization={Department of Physics, Faculty of Mathematics and Natural Sciences, Universitas Padjadjaran},
  addressline={Jl. Raya Bandung-Sumedang KM 21, Jatinangor},
  city={Sumedang},
  postcode={45363},
  state={West Java},
  country={Indonesia}}

\begin{abstract}
Plane-wave DFT+$U$ calculations of magnetic supercells can exhaust memory during
orbital initialisation or stall between spin configurations. We studied Zn in
electron-doped \eccochem{} using DFTK on a 64~GB node, in cells of 28--126 atoms.
The temporary array for orbital transfer through the full fast Fourier transform
grid occupied 21--25 orbital blocks. We replaced it with a direct copy for
identical plane-wave mappings and an index map for different mappings on a common
grid. In 12 small synthetic tests, both paths preserved the orbital subspace and
reduced Julia-allocated bytes by 80.5--82.6\,\%. In matched 112-atom calculations,
direct copying reduced first-step peak resident memory from 44.6 to 27.9~GiB
with little change in step time.
A fixed-spin-moment search seeded unrestricted refinement of a stalled 126-atom Zn cell.
An ordinary self-consistent-field restart amplified its density residual about
nineteenfold on two attempts, and tighter tolerances allowed verification. All 23
accepted main-series calculations and four follow-ups passed their first restart
step within their assigned limits. At 126 atoms, a second $k$-point star shifted
the net moment by $0.020\,\muB$ per Zn and wider Gaussian smearing shifted it by
$0.160\,\muB$. The Zn-sphere excess charge and the aligned Zn--Cu $3d$ level
difference stayed within the chosen tolerances in both tests, whereas the cell
moment did not under wider smearing.
\end{abstract}


\end{frontmatter}

\section{Introduction}
\label{sec:context}

Magnetic impurities in correlated metals can disturb the surrounding moments over several
lattice spacings~\cite{Alloul2009}, so calculations often need supercells of more than 100 atoms.
Two questions then precede any physical interpretation. Can the calculation fit in the memory of one
compute node and reach a verified solution? Does a computed change belong to the impurity,
or to the moment of the whole cell? We address both questions for Zn in an
electron-doped cuprate under a fixed memory budget. We trace a memory peak to orbital
initialisation and verify recovered magnetic states by unrestricted restarts.

The distinction between local and cell-wide observables matters even at fixed composition.
In our 126-atom cell, increasing the Gaussian smearing width changed the net moment by
$0.16\,\muB$ per Zn. The excess charge in the Zn sphere relative to the corresponding
Cu sphere in the Zn-free cell changed by only $0.00010\,e$ (Sec.~\ref{sec:res-technical}).

Plane-wave density-functional theory (DFT)~\cite{Hohenberg1964,Kohn1965} with an on-site Hubbard
correction (DFT+$U$)~\cite{Anisimov1991,Dudarev1998} is widely used for transition-metal oxides.
Iterative Kohn--Sham solvers~\cite{Payne1992,Kresse1996} in codes such as Quantum ESPRESSO and
ABINIT~\cite{Giannozzi2009,Gonze2020} must store orbital blocks during the self-consistent
field (SCF) iteration. A distributed implementation reached 16\,384 atoms on the
Sunway supercomputer~\cite{Jiang2025}, and on GPUs, profiling the memory peaks of individual stages
in PyPWDFT identified temporary allocations that limited the feasible system size~\cite{Gao2026}.
Separating individual operations from full SCF calculations also helps interpret performance
benchmarks, as illustrated by GPU tests in ABINIT~\cite{LygatsikaAbinit}. Cross-code verification
compares converged equations of state between implementations~\cite{Bosoni2024}.
For a defect series, a further question is how much the observables of a verified state
change with cut-off, smearing and sampling.

Large metallic and magnetic DFT+$U$ supercells also pose numerical difficulties beyond memory.
Inhomogeneous screening and small magnetic dielectric eigenvalues slow or stall SCF iterations~\cite{HerbstLevitt2021,Barat2026}, on-site Hubbard potentials create
competing occupation-matrix minima~\cite{Meredig2010,AllenWatson2014,Ponet2024}, and
fixed-spin-moment (FSM) calculations constrain the total moment to explore such energy
landscapes~\cite{SchwarzMohn1984,Moruzzi1986}. Point-defect supercells further require controlled
error bounds and systematic checks of the cut-off, smearing and Brillouin-zone
sampling~\cite{Freysoldt2014,Cances2022,Janssen2024,Nascimento2026}.

Our application is Zn substitution in an electron-doped cuprate. In the T$'$ structure of
RE$_{2-x}$Ce$_x$CuO$_4$, CuO$_2$ planes without apical oxygen alternate with fluorite-like
RE$_2$O$_2$ layers~\cite{Tokura1989,Armitage2010}, and antiferromagnetic order persists to higher
doping than in the hole-doped compounds~\cite{Armitage2010}. Magnetotransport in overdoped
La$_{2-x}$Ce$_x$CuO$_4$ links antiferromagnetic scattering to $T_c$~\cite{Duffy2026}, and in
Nd$_{1.85}$Ce$_{0.15}$CuO$_{4-\delta}$ reductive annealing changes the low-energy spin response at
fixed Ce content~\cite{Krighaar2026}. Substituting nonmagnetic Zn$^{2+}$ ($3d^{10}$) for Cu$^{2+}$
($3d^9$) perturbs this spin system directly at a Cu site.

The magnetic response to Zn varies across these compounds. Zero-field muon spin relaxation
measurements indicate that Zn substitution enhances Cu-spin correlations in
Eu$_{2-x}$Ce$_x$Cu$_{1-y}$Zn$_y$O$_{4+\alpha-\delta}$ (ECCO) at $x=0.15$~\cite{Risdiana2018}.
At the same Ce content, the diamagnetic onset near 11~K in the Zn-free sample was absent when
Zn replaced 1\,\% of the Cu~\cite{Pratama2022}. In contrast, the same muon technique found no Zn-induced
slowing of Cu-spin fluctuations in moderately oxygen-reduced
Pr$_{0.86}$LaCe$_{0.14}$Cu$_{1-y}$Zn$_y$O$_{4+\alpha-\delta}$~\cite{Risdiana2010}.

In overdoped ECCO, the dependence of the effective magnetic moment on composition
illustrates why Ce and Zn concentrations must be distinguished. At fixed Zn content
($y=0.03$), the effective moment extracted from susceptibility increased as $x$ rose
from 0.16 to 0.19~\cite{Pratama2023ECCO}. A recent preprint reports the same trend
between $x=0.16$ and 0.17 in Zn-substituted ECCO~\cite{Farras2026ECCO}. At fixed
Ce content ($x=0.19$), however, the effective moment decreased as $y$ increased
from 0 to 0.03~\cite{Pratama2025}. These bulk measurements leave open how the
response is distributed among the Cu sites near Zn.

For comparison, in hole-doped cuprates Zn lowers
$T_c$ in underdoped samples~\cite{Fukuzumi1996} and produces a resonance near the
Fermi level~\cite{Pan2000}. Nuclear magnetic resonance measurements reveal a
staggered spin polarisation on Cu sites around Zn in these hole-doped
systems~\cite{Alloul1991,Mahajan1994,Julien2000Zn,Ouazi2006Zn}.
Refs.~\cite{Alloul2009,Balatsky2006} review these observations.

We calculate the site-resolved Cu response to Zn in a metallic antiferromagnetic
(AFM) reference plane at $x=0.15$, using additional electrons and a compensating background
in place of explicit Ce. Dilute compositions such as $y\le0.0075$ would require at least 134 Cu sites (938 atoms)
per Zn; even our largest cell (126 atoms) contains 5.56\,\% Zn on the Cu sublattice.
We use the experiments to motivate the choice of defect and do not compare the concentrations
quantitatively.

\paragraph*{Contributions} We use the CPU implementation of DFTK~\cite{DFTK2021} in
Julia~\cite{Bezanson2017}. We examine three decisions that arise when computing a
defect series on one node.
(i)~\emph{Which cells fit?} We replace an all-band transfer through the full fast Fourier
transform (FFT) grid in DFTK~0.8.2~\cite{DFTKsoftware} with two paths on a shared grid.
We test both paths against dense staging using identical input orbitals and
measure the first-step peak separately for opposite spins at the same point.
We express the temporary allocation and the measured peak in orbital-block units
(Sec.~\ref{sec:memory}).
(ii)~\emph{Which states satisfy the equations?} We combine joint density and occupation
mixing, symmetry projection for Zn-free cells, continuation and fixed-spin initialisation.
An ordinary restart tests each accepted state. A local linearisation explains how a
small final residual can grow on restart and motivates a diagnostic for choosing a
retry tolerance (Sec.~\ref{sec:scf}).
(iii)~\emph{Which observables persist?} Electron counting and a Gaussian-tail estimate
relate the net moment to spin populations at the sampled points. Two matched
follow-up pairs at 126 atoms test sampling and smearing separately
(Sec.~\ref{sec:zn}). The fixed-spin and restart procedures are established techniques, whose use and limitations
we quantify in the same defect series. The new elements are the two transfer paths that replace
full-grid staging when DFTK initialises one orbital block from another, a measured relation
between the final solver residual and the first restart residual for a failed and a repeated
verification, and an electron-counting check that ties the net moment of a sparsely sampled
cell to its spin populations.

We evaluate four aspects that apply equally at other memory ceilings. \emph{Memory} is the
first-step peak in units of the orbital block, $P/u$, with a physical reserve of 5~GiB without paging.
\emph{Time} is the wall time per SCF step and spin-resolved $k$-point, its scaling with cell size
and the machine time spent on recovery, with a limit of two days per calculation, comparable to common
batch-queue limits. \emph{Self-consistency} requires every accepted result to pass an unrestricted
restart in the original equations and asks whether failures were detected automatically and
recovered from checkpoints. \emph{Numerical sensitivity} compares the changes of local and
cell-wide observables under changes of sampling, smearing and cut-off with stated limits.
Section~\ref{sec:discussion} discusses all four. Further details are in the
Supplementary Material.

\section{Model and methods}
\label{sec:physics}

\subsection{Crystal structure, supercells and magnetic order}

\begin{figure*}[t]
\centering
\includegraphics[width=\textwidth]{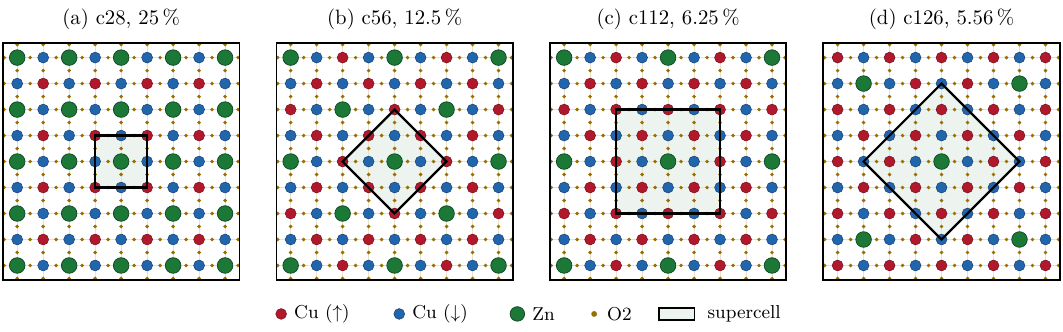}
\caption{CuO$_2$ plane of the four supercells of 28, 56, 112 and 126 atoms (one cell shaded and
outlined, centred on a Zn). Red and blue circles are Cu on the spin-up and spin-down sublattices of
the AFM host, green circles are Zn (one per cell, on the spin-up sublattice), and small ochre dots
are the in-plane oxygens O2.}
\label{fig:cells}
\end{figure*}

We use a fixed T$'$ geometry with the parameters
$I4/mmm$, $a=3.90778$~\AA{}, $c=11.8622$~\AA{} and $z_{\mathrm{RE}}=0.3515$.
The unrelaxed sites are Cu at $2a$, RE at $4e$,
O1 (fluorite layer) at $4d$ and O2 (CuO$_2$ plane) at $4c$. Collinear checkerboard AFM order is
represented in a 14-atom host cell (two formula units), whose lattice vectors are the columns of
\begin{equation}
\mathsf{L}_{\mathrm{h}}=\bigl[\mathbf{A}_1,\mathbf{A}_2,\mathbf{A}_3\bigr]
=\begin{pmatrix} a & -a & a/2\\ a & a & a/2\\ 0 & 0 & c/2\end{pmatrix},
\label{eq:host}
\end{equation}
with Cu$_1$ at the origin and Cu$_2$ at $(a,0,0)$ carrying opposite moments. A supercell is
$\mathsf{L}=\mathsf{L}_{\mathrm{h}}\mathsf{M}$, with integer matrices
\begin{align}
\mathsf{M}_{28}&=\left(\begin{smallmatrix}1&1&0\\-1&1&0\\0&0&1\end{smallmatrix}\right),\quad
\mathsf{M}_{56}=\left(\begin{smallmatrix}2&0&0\\0&2&0\\0&0&1\end{smallmatrix}\right),\nonumber\\
\mathsf{M}_{112}&=\left(\begin{smallmatrix}2&2&0\\-2&2&0\\0&0&1\end{smallmatrix}\right),\quad
\mathsf{M}_{126}=\left(\begin{smallmatrix}3&0&0\\0&3&0\\0&0&1\end{smallmatrix}\right).
\label{eq:supercells}
\end{align}
The cells contain $14\det\mathsf{M}$ atoms and $N_{\mathrm{Cu}}=2\det\mathsf{M}$ Cu sites, and
their volumes are $\Omega=\det\mathsf{M}\,a^2c$ (Fig.~\ref{fig:cells}). One Zn replaces the Cu at
the origin, on the spin-up sublattice. The Zn concentration is $c=n_{\mathrm{Zn}}/N_{\mathrm{Cu}}=25$,
12.5, 6.25 and 5.56\,\%, and the in-plane Zn--Zn distance is 7.82, 11.05, 15.63 and 16.58~\AA{}. Because
$\mathsf{M}$ leaves $\mathbf{A}_3$ unchanged, Zn images in adjacent planes are
$|\mathbf{A}_3|=6.54$~\AA{} apart in every cell. For every Zn cell a Zn-free \emph{twin}, a
pristine reference cell with the same lattice, FFT grid and $k$-points, is computed; all reported
changes are twin differences. The starting moments are $\pm1$ on the two Cu sublattices and $0$ on
all other atoms.

\subsection{\texorpdfstring{Kohn--Sham DFT+$U$}{Kohn-Sham DFT+U}}
\label{sec:hubbard}

We solve the collinear spin-polarised Kohn--Sham equations with fractional
occupations~\cite{Mermin1965}. We use Gaussian smearing for numerical integration.
The width $\sigma$ has no direct interpretation as a sample temperature~\cite{DosSantosMarzari2023}.
The spin densities
$\rho_\sigma(\br)=\sum_{\bk}w_{\bk}\sum_n f_{n\bk\sigma}|\psi_{n\bk\sigma}(\br)|^2$ are built from
Bloch orbitals with occupations $f_{n\bk\sigma}\in[0,1]$ and $k$-point weights $w_{\bk}$, with
$\rho=\rho_\up+\rho_\dn$ and $m=\rho_\up-\rho_\dn$. We use scalar-relativistic
norm-conserving pseudopotentials~\cite{Hamann2013} from the PseudoDojo
table~\cite{vanSetten2018} for Cu (19 valence electrons), Zn (20), O (6) and Eu$^{3+}$
(11, with the $4f$ shell frozen in the core). The free energy includes the kinetic,
pseudopotential, Hartree, PBE exchange--correlation~\cite{Perdew1996} and Ewald
energies, the smearing correction $-\sigma S$ and a rotationally invariant Hubbard
correction~\cite{Anisimov1991,Liechtenstein1995,Anisimov1997} on the Cu~$3d$ shell
in the form of Dudarev \emph{et al.}~\cite{Dudarev1998},
\begin{equation}
E_U=\frac{U}{2}\sum_{I\in\mathrm{Cu}}\sum_{\sigma}
\Tr\bigl[\nmat^{I\sigma}\bigl(\mathbb{I}-\nmat^{I\sigma}\bigr)\bigr],
\label{eq:EU}
\end{equation}
with the $5\times5$ on-site occupation matrices
\begin{equation}
n^{I\sigma}_{mm'}=\sum_{\bk}w_{\bk}\sum_n f_{n\bk\sigma}\,
\langle\tilde\varphi^{I}_{m}|\psi_{n\bk\sigma}\rangle\langle\psi_{n\bk\sigma}|\tilde\varphi^{I}_{m'}\rangle .
\label{eq:nocc}
\end{equation}
Here $\tilde\varphi^I_m$ are the pseudo-atomic $3d$ orbitals of site $I$ after symmetric
L\"owdin orthonormalisation~\cite{Lowdin1950} against the atomic orbitals of \emph{all} atoms. The
Hubbard potential,
\begin{equation}
\hat V^\sigma_U=\sum_{I\in\mathrm{Cu}}\sum_{mm'}|\tilde\varphi^I_m\rangle\,
U\bigl(\tfrac12\delta_{mm'}-n^{I\sigma}_{mm'}\bigr)\,\langle\tilde\varphi^I_{m'}| ,
\label{eq:VU}
\end{equation}
is the only term of the Kohn--Sham Hamiltonian $\hat H_\sigma[\rho,\nmat]$ that depends on $\nmat$.
The on-site interaction depends on the compound, the oxidation state and the
coordination~\cite{Czyzyk1994,Bastonero2025}. We use $U=7$~eV, the midpoint of the
5--9~eV sensitivity interval, as a common reference across sizes for the same Cu projectors.
This is a model parameter without a material-specific first-principles calibration here.
Zn $3d$ receives no Hubbard correction.

\subsection{Electron doping and smearing}

The substitution of Ce$^{4+}$ for Eu$^{3+}$ is represented by $x=0.15$ additional electrons per
formula unit and a uniform compensating background:
\begin{equation}
N=\sum_{I}Z_I+x\,n_{\mathrm{fu}},\qquad
E_{\mathrm{H}}=\frac{\Omega}{2}\sum_{\bG\neq0}\frac{4\pi\,|\hat\rho(\bG)|^2}{|\bG|^2},
\label{eq:doping}
\end{equation}
with $Z_I$ the valence charges and $n_{\mathrm{fu}}=N_{\mathrm{Cu}}$ (Zn included). Omitting the
$\bG=0$ components is equivalent to a background charge density $+x\,n_{\mathrm{fu}}/\Omega$, a
virtual-crystal-like approximation~\cite{Bellaiche2000}. Explicit Ce ions are not an option at
these sizes, since the cells would contain $x\,n_{\mathrm{fu}}=0.6$, 1.2, 2.4 and 2.7 of them. The
electron counts are $N=260.6$, 521.2, 1042.4 and 1172.7 for the c28, c56, c112 and c126 twins, and
one more in each Zn cell. Smearing aids Brillouin-zone integration in
metals~\cite{DosSantosMarzari2023}; we use Gaussian smearing~\cite{FuHo1983} of width $\sigma$ and
fix the Fermi level $\eF$ by the electron count:
\begin{equation}
f_{n\bk\sigma}=\tfrac12\erfc\!\Bigl(\frac{\varepsilon_{n\bk\sigma}-\eF}{\sigma}\Bigr),\qquad
\sum_{\sigma\bk n}w_{\bk}f_{n\bk\sigma}=N. \label{eq:occ}
\end{equation}
The reference width is $\sigma=0.003$~Ha\footnote{Energies are given in hartree
(1~Ha $=27.211$~eV $=4.3597\times10^{-18}$~J) or eV, lengths in \AA{} (1~\AA{} $=0.1$~nm), magnetic
moments in Bohr magnetons ($1\,\muB=9.2740\times10^{-24}$~J\,T$^{-1}$) and memory in GiB
($2^{30}$~bytes) or GB ($10^9$~bytes).} (81.6~meV), with checks at $0.005$~Ha (136~meV) at
56 and 126 atoms.

\subsection{Observables and an electron-counting identity}
\label{sec:observables}

\paragraph*{Local quantities} Charges $q_I$ and moments $\mu_I$ are the integrals of $\rho$ and $m$
over non-overlapping atomic spheres of radius $R^{\mathrm{s}}_I$ ($1.10$~\AA{} for Cu and Zn,
$1.40$~\AA{} for RE, $0.80$~\AA{} for O). At the substitution site the excess charge is
$\Delta q_{\mathrm{Zn}}=q_{\mathrm{Zn}}-q_{\mathrm{Cu}}^{\mathrm{tw}}$, using the
same sphere in the matched twin. We report Cu moments from the occupation matrices,
$m_I=\Tr\nmat^{I\up}-\Tr\nmat^{I\dn}$. We group Cu sites by sublattice and the numbers of
Zn neighbours at $a$, $\sqrt2a$ and $2a$. Sites within a coordination group can be
symmetry inequivalent. The occupied $3d$ band centre of a site, measured from $\eF$, is
\begin{equation}
\bar\varepsilon_d^{I}=\frac{\sum_{\sigma\bk n}w_{\bk}f_{n\bk\sigma}P^I_{n\bk\sigma}
(\varepsilon_{n\bk\sigma}-\eF)}{\sum_{\sigma\bk n}w_{\bk}f_{n\bk\sigma}P^I_{n\bk\sigma}},
\label{eq:dcentre}
\end{equation}
with the $3d$ weight $P^I_{n\bk\sigma}=\sum_{m}|\langle\tilde\varphi^I_m|\psi_{n\bk\sigma}\rangle|^2$.

\paragraph*{Level alignment} As in supercell defect calculations~\cite{Freysoldt2014}, the offset
between the Zn cell and its twin is read from the electrostatic potential
$V_{\mathrm{es}}=V_{\mathrm{loc}}+V_{\mathrm{H}}$ averaged in the spheres of the distant RE$_2$O$_2$
layer:
\begin{align}
\Delta V&=\bigl\langle\overline{V}^{\mathrm{Zn}}_{\mathrm{es},I}-\overline{V}^{\mathrm{tw}}_{\mathrm{es},I}\bigr\rangle_{I\in\mathrm{RE,O1}},
\nonumber\\
\Delta\varepsilon_{\mathrm{Zn-Cu}}&=\bigl(\bar\varepsilon_d^{\mathrm{Zn}}+\eF^{\mathrm{Zn}}\bigr)
-\bigl(\bar\varepsilon_d^{\mathrm{Cu,tw}}+\eF^{\mathrm{tw}}\bigr)-\Delta V ,
\label{eq:align}
\end{align}
where $\bar\varepsilon_d^{\mathrm{Cu,tw}}$ refers to the Cu that the Zn replaces.

\paragraph*{Electron counting} Let $N_\sigma=\int\rho_\sigma$ and $M=N_\up-N_\dn=\int m$. In the
one-band picture every Cu contributes one $d_{x^2-y^2}$ hole whose spin follows its sublattice,
the doped electrons $xN_{\mathrm{Cu}}$ fill these states, and Zn carries no moment. With the AFM
twin as reference ($M=0$), removing one spin-up moment per Zn and splitting the doped electrons as
$\delta N_\up+\delta N_\dn=xN_{\mathrm{Cu}}$ gives
\begin{equation}
M=\delta N_\up-\delta N_\dn-n_{\mathrm{Zn}},\qquad
\delta N_\up=\tfrac12\bigl(xN_{\mathrm{Cu}}+M+n_{\mathrm{Zn}}\bigr).
\label{eq:split}
\end{equation}
If the spin-down channel is gapped and holds no doped electrons ($\delta N_\dn=0$),
\begin{equation}
\frac{M_{\mathrm{hm}}}{n_{\mathrm{Zn}}}=\frac{x}{c}-1 ,
\label{eq:halfmetal}
\end{equation}
which is $-0.6$, $-0.4$, $+0.2$, $+1.4$ and $+1.7\,\muB$ for $c=37.5$, 25, 12.5, 6.25 and
5.56\,\%. Unpolarised doping gives $M/n_{\mathrm{Zn}}=-1$. In the zero-smearing limit of a
single $k$-point star of weight one, a channel gapped at $\eF$ holds an integer number of
doped electrons. For one Zn the
moment can then lock to the ladder
\begin{equation}
M=\frac{x}{c}-1-2j\quad\text{or}\quad M=2i-\frac{x}{c}-1 ,\qquad i,j=0,1,\dots,
\label{eq:ladder}
\end{equation}
where $j$ counts doped electrons in a gapped spin-down channel and $i$ those in a gapped
spin-up channel. These labels follow the initial Cu sublattices even when $M$ changes sign.
For $c=5.56\,\%$ ($x/c=2.7$) the lowest rungs are $\pm1.7$ and $\pm0.3\,\muB$.
For a spin-down gap at the sampled points, retaining the nearest levels below and above
$\eF$, $\varepsilon_H<\eF<\varepsilon_L$, at each $\bk$ gives
\begin{equation}
\delta N_\dn\simeq j+\sum_{\bk}w_{\bk}\,\tfrac12\Bigl[\erfc\Bigl(\frac{\varepsilon_L-\eF}{\sigma}\Bigr)
-\erfc\Bigl(\frac{\eF-\varepsilon_H}{\sigma}\Bigr)\Bigr]
\label{eq:tail}
\end{equation}
from Eq.~\eqref{eq:occ}. This two-edge approximation omits more distant levels and any
additional degenerate edge states. At fixed electron count the moment shifts by
$-2(\delta N_\dn-j)\,\muB$. Using eigenvalues and $\eF$ from the same solution tests internal
consistency (Sec.~\ref{sec:res-doping}). A gap at the sampled points alone cannot establish a
gap throughout the Brillouin zone.

\subsection{Discretisation and Brillouin-zone sampling}
\label{sec:kpoints}

Orbitals are expanded in plane waves with $|\bk+\bG|^2/2<\Ecut=40$~Ha (checked at 50~Ha), that is,
$\NPW\simeq\Omega(2\Ecut)^{3/2}/(6\pi^2)=2.95\times10^4$, $5.91\times10^4$, $1.18\times10^5$ and
$1.33\times10^5$ per $k$-point for c28, c56, c112 and c126. Densities and potentials live on an FFT
grid that represents $\rho$ exactly up to $|\bG|=2\sqrt{2\Ecut}$: $90\times90\times80$,
$128\times128\times80$, $192\times192\times80$ and $192\times192\times75$ points, or
$\NFFT\approx21$--$25\,\NPW$, restricted to sizes compatible with the half-cell translations of the
twin so that Zn-cell and twin fields can be subtracted point by point. With
$\Nb\simeq1.2\,N/2$ bands, the occupation of the highest band remains below $10^{-12}$.
At c56 the twins used 314 bands and the Zn cells 315. We use 315 for the c56 memory model.
Twin starts use a tiled 14-atom host or a previous same-cell reference (Supplementary Sec.~S1).

For each selected $k$-point star we use one representative with weight proportional to
the number of distinct points in that star, normalised over the selection. In the
supercell coordinates of Eq.~\eqref{eq:supercells}, the in-plane images of $(k_1,k_2)$
for c28 and c112 are $\pm(k_1,k_2)$ and $\pm(k_2,k_1)$. For c56 and c126 the two
signs in $(\pm k_1,\pm k_2)$ vary independently.

Alongside Monkhorst--Pack meshes~\cite{Monkhorst1976} we use special-point
sets~\cite{Chadi1973} with $k_3=0$ (Table~\ref{tab:cells}). The six stars of c56 kA
cover 24 of the 36 points of a shifted $6\times6$ mesh. The six disjoint stars
of kB cover 18 of the 25 points of an unshifted $5\times5$ mesh.
At c112 the two diagonal representatives $(-\frac{5}{12},-\frac{5}{12})$ (kA)
and $(-\frac{7}{16},-\frac{7}{16})$ (kB) each generate a two-point star.
At c126, $(-\frac{5}{12},-\frac{1}{4})$ (kA, shifted $6\times6$ mesh) and
$(-\frac{3}{8},-\frac{1}{4})$ (kC, unshifted $8\times8$ mesh) each generate a
four-point star. Each c112 or c126 calculation used one star with unit weight.
The number of spin-resolved $k$-points $\nks$ is twice the number of stars.

Hubbard models of Zn in cuprates can include an explicit Zn $4s$ orbital~\cite{denHertog1998}.
For choosing candidate $k$-sets we use a simpler one-band mean-field model in which Zn is a
vacancy, fitted to the DFT host band ($t=0.341$, $t'=-0.157$, $t''=0.044$~eV,
$U_{\mathrm{m}}=2.08$~eV; Supplementary Sec.~S6). A candidate set is accepted if it reproduces a dense reference mesh of the model to $0.01\,e$ in
$\delta N_\up$ and one percentage point in the relative moment changes at six parameter points.
Within the memory budget no set meets this test at 12.5, 6.25 or 5.56\,\%; the model's worst-case
errors are $0.010\,e$ (kA) and $0.015\,e$ (kB) for c56, $0.044\,e$ and $0.038\,e$ for c112, and
$0.079\,e$ (kA) and $0.084\,e$ (kC) for c126.

\begin{table*}[t]
\caption{Supercells, discretisation and sampling. Each Zn-free twin has the same lattice, grid and
$k$-points as its Zn cell. $\NPW$ estimates the number of plane waves per $k$-point from the
reciprocal-space volume. $\Nb$ gives the computed bands (twin/Zn where different).
The block size $u$ uses the Zn band count in Eq.~\eqref{eq:unit}. $\nks$ counts spin-resolved
$k$-points and $N_{\mathrm{sym}}$ counts retained symmetry operations (twin/Zn).}
\label{tab:cells}
\footnotesize
\centering
\setlength{\tabcolsep}{3.5pt}\resizebox{\textwidth}{!}{\begin{tabular}{lccccccccllcc}
\toprule
Cell & Atoms & $N_{\mathrm{Cu}}$ & $c$ (\%) & $d^{\parallel}_{\mathrm{Zn-Zn}}$ (\AA) & $N$ (twin) & $\NPW$ & $\Nb$ & $u$ (GiB) & FFT grid & $k$-set & $\nks$ & $N_{\mathrm{sym}}$ \\
\midrule
c28  & 28  & 4  & 25   & 7.82  & 260.6  & 29\,542  & 158 & 0.070 & $90\times90\times80$   & $6\times6\times2$ & 52 & 8/4 \\
     &     &    &      &       &        &          &     &       & $90\times90\times80$   & $3\times3\times1$ ($U=5,9$ eV) & 8 & 8/4 \\
     &     &    &      &       &        & 41\,284  & 158 & 0.097 & $100\times100\times90$ & $3\times3\times1$ ($\Ecut=50$ Ha) & 8 & 8/4 \\
c56  & 56  & 8  & 12.5 & 11.05 & 521.2  & 59\,083  & 314/315 & 0.277 & $128\times128\times80$ & kA (6 stars, $\sigma=3,5$ mHa) & 12 & 16/4 \\
     &     &    &      &       &        &          &     &       & $128\times128\times80$ & kB (6 stars) & 12 & 16/4 \\
     &     &    &      &       &        &          &     &       & $128\times128\times80$ & $4\times4\times1$, shifted & 8 & 16/4 \\
c112 & 112 & 16 & 6.25 & 15.63 & 1042.4 & 118\,167 & 627 & 1.104 & $192\times192\times80$ & kA or kB (1 star each) & 2 & 32/4 \\
c126 & 126 & 18 & 5.56 & 16.58 & 1172.7 & 132\,938 & 705 & 1.397 & $192\times192\times75$ & kA ($\sigma=3,5$ mHa) or kC (1 star each) & 2 & 36/4 \\
\bottomrule
\end{tabular}}
\end{table*}

\subsection{Device and implementation}
\label{sec:physics-code}

All calculations ran on one desktop workstation: an Intel Core i9-13900K with eight performance
and 16 efficiency cores, $2\times32$~GB of DDR5 memory run at 4800~MT/s (63.8~GiB usable) and
Windows~11 Pro, with Julia~1.13.3~\cite{Bezanson2017}, DFTK~0.8.2~\cite{DFTK2021,DFTKsoftware},
FFTW~\cite{FrigoJohnson2005}, Libxc~\cite{Lehtola2018} and spglib~\cite{Togo2024}. Its fixed
memory stands in for the per-node or per-device limit of a cluster or GPU. Production calculations ran one at a
time with 16 threads on the performance cores (Supplementary Sec.~S2). The \emph{main series} denotes
the 23 accepted calculations at 28--126 atoms. Two follow-up pairs at 126 atoms were added
afterwards and are reported separately (Sec.~\ref{sec:res-technical}). The fork~\cite{DFTKfork} allows the
non-integer electron count of Eq.~\eqref{eq:doping}, and the Hubbard term uses
L\"owdin-orthonormalised atomic projectors.
All observables of Sec.~\ref{sec:observables} are computed from the converged orbitals, densities,
potentials and occupation matrices. Supplementary Table~S1 and Listings~S1 and~S2 give the solver
settings and core code of Secs.~\ref{sec:memory} and~\ref{sec:scf}.

\paragraph*{AI-assisted code development and analysis} Generative AI tools assisted, under the
authors' direction, with software development, data analysis and workflow automation. Gemini~4
Carbon (Google) helped diagnose stalled runs, memory pressure and inconsistent physical outputs.
Claude Opus~5.5 (Anthropic) assisted with refactoring and documenting the DFTK fork, monitoring
resource use and recording run histories. Codex with GPT-6.3 Astra (OpenAI) assisted with solver
review, the script for the follow-up calculations, the orbital-transfer benchmark, comparison scripts and the analysis of spin-resolved occupations. We
compared memory use in matched first-step tests, verified accepted SCF states by
unrestricted restarts and checked the analysis against the saved output. The data
statement identifies the archived material.

\section{Memory: the first-step transient and its removal}
\label{sec:memory}

\subsection{Cost and memory model}
\label{sec:cost}

\paragraph*{Cost} One LOBPCG iteration at one $k$-point and spin applies $\hat H_\sigma$ to a
block of $\Nb$ vectors, through FFTs for the local potential and through products with the
pseudopotential projectors and Hubbard orbitals, and performs a Rayleigh--Ritz step on the
$3\Nb$-dimensional search space. Since $\Nb$ and the numbers of projectors and orbitals grow as
$N$, and $\NPW$ and $\NFFT$ as $\Omega\propto N$, the FFT part grows as $N^2\log N$ and the
projector, orthogonalisation and subspace parts as $N^3$. A whole SCF step is modelled as
\begin{equation}
t_{\mathrm{step}}\simeq\nks\,(a+b\,D)+c ,
\label{eq:tstep}
\end{equation}
where $D$ is the mean number of LOBPCG iterations per $k$-point (DFTK's ``Diag''), $b$ the cost of
one iteration per spin-resolved $k$-point, $a$ the remaining per-$k$ cost (density, occupation
matrices, projector set-up) and $c$ the cost per step that does not depend on $k$ (mixing,
preconditioner, energies, checkpoint).

\paragraph*{Memory} The natural unit of memory is one block of $\Nb$ complex double-precision
plane-wave vectors,
\begin{equation}
u=16\,\Nb\,\NPW\ \text{bytes}\ \propto N^2 ,
\label{eq:unit}
\end{equation}
which is 0.070, 0.277, 1.104 and 1.397~GiB for c28, c56, c112 and c126 (Table~\ref{tab:cells}).
Orbitals, projectors and eigensolver work arrays are all multiples of $u$, so we model the steady
working set during the SCF and the peak resident memory as
\begin{equation}
W\simeq w\,\nks\,u,\qquad P\simeq u\,\bigl(\alpha\,\nks+\beta\bigr),
\label{eq:memmodel}
\end{equation}
where $\beta$ collects the $k$-independent transient: the work arrays of the block being diagonalised,
temporary buffers and memory not yet returned by Julia's garbage collector. The coefficients $w$,
$\alpha$ and $\beta$ are measured in Sec.~\ref{sec:res-memory}. Jobs were scheduled with an a~priori
model,
\begin{equation}
P_0=1.2\,\bigl[2.0+0.19\,\nks\,(N_{\mathrm{at}}/14)^2\bigr]~\mathrm{GB},
\label{eq:memory0}
\end{equation}
calibrated on 28- and 56-atom cells. In the units of Eq.~\eqref{eq:unit} it reads
$P_0\simeq12.2\,\nks u+2.4$~GB: it has no $\beta$ term.

\subsection{The first-step transient and its removal}
\label{sec:memfix}

At the first SCF step DFTK processes the spin-resolved $k$-blocks in sequence. In the
absence of starting orbitals it uses \code{interpolate_kpoint} to initialise each block after
the first from its immediate predecessor. The one-star c112 and c126 calculations have two blocks
at the same $\bk$, spin up followed by spin down. With several stars the preceding block
can have a different $\bk$. The original routine copied the coefficients through a buffer
spanning the full FFT grid for every band, $\NFFT\Nb$ complex numbers, that is
\begin{equation}
u_{\mathrm{buf}}=\frac{\NFFT}{\NPW}\,u\approx(21\text{--}25)\,u ,
\label{eq:buffer}
\end{equation}
or 27.55~GiB for c112 and 29.05~GiB for c126. The ratio in Eq.~\eqref{eq:buffer}
assumes equal precision and band count in both arrays. For the 40~Ha grids of
Table~\ref{tab:cells} it is 21.93, 22.18, 24.96 and 20.80, respectively, in order of
increasing cell size.

A continuum estimate explains the scale. Write $R=\sqrt{2\Ecut}$. For a large basis,
approximate the orbital count by the volume of the sphere of radius $R$ divided by the
reciprocal primitive-cell volume. An ideal cubic FFT box enclosing the density sphere
of radius $2R$ has side $4R$. The corresponding volume ratio is
\begin{equation}
 \left(\frac{\NFFT}{\NPW}\right)_{\mathrm{continuum}}
 \simeq\frac{(4R)^3}{4\pi R^3/3}=\frac{48}{\pi}\approx15.3 .
 \label{eq:ratio}
\end{equation}
Discrete lattice counts, box shape and grid rounding preclude a universal finite-basis
bound from this estimate. We use the tabulated grid sizes for memory accounting.

The staging array could coexist with work arrays of the first block. Our fork copies
the coefficients directly when the ordered grid mappings coincide, as for opposite
spins at the same $\bk$. Otherwise, on a common FFT grid it looks up each output
index in the input mapping, sets absent rows to zero and reorthonormalises the result
(Algorithm~\ref{alg:interp}). DFTK's existing \code{transfer_mapping} handles transfers
between reciprocal-equivalent points~\cite{DFTKsoftware}. Initial guesses can also
link inequivalent points, for which we match the periodic coefficients at common
$\bG$. With no supplied guess, setting \code{interpolate_kpoints=false} in DFTK's
block diagonalisation routine draws fresh random orbitals~\cite{DFTKsoftware}. Our method retains
the preceding block's coefficients wherever the bases overlap and keeps the same QR step.
Optional full garbage collection after each block helps release work arrays.
The main-series c112 calculations used the original routine.
The matched c112 tests used per-block collection in both variants. The c126 calculations
used the revised interpolation and per-block collection. Section~\ref{sec:res-memory}
compares the two implementations on the same input.

\begin{algorithm}[t]
\caption{Initialising the orbital block $C_{\mathrm{out}}$ at $\bk_{\mathrm{out}}$ from the block
$C_{\mathrm{in}}$ at $\bk_{\mathrm{in}}$ (\texttt{interpolate\_kpoint}). The maps $g_{\mathrm{in}}$
and $g_{\mathrm{out}}$ give the FFT-grid index of each plane wave of the two spheres.}
\label{alg:interp}
\small
\begin{algorithmic}[1]
\Statex \textbf{Original:} dense staging, $\NFFT\Nb$ extra numbers
\State $T\gets0\in\mathbb{C}^{\NFFT\times\Nb}$ \Comment{$(\NFFT/\NPW)\,u$}
\State $T[g_{\mathrm{in}},:]\gets C_{\mathrm{in}}$ \Comment{scatter}
\State $C_{\mathrm{out}}\gets T[g_{\mathrm{out}},:]$ \Comment{gather}
\State \Return QR-orthonormalised $C_{\mathrm{out}}$
\Statex \textbf{Revised:} copy or map on a common grid
\If{$g_{\mathrm{out}}=g_{\mathrm{in}}$} \Comment{same sphere}
\State $C_{\mathrm{out}}\gets\mathrm{copy}(C_{\mathrm{in}})$
\Else
  \For{$j=1,\dots,N_{\mathrm{PW,out}}$}
    \State $i\gets g_{\mathrm{in}}^{-1}\bigl(g_{\mathrm{out}}[j]\bigr)$, or 0 if absent \Comment{hash}
    \State $C_{\mathrm{out}}[j,:]\gets C_{\mathrm{in}}[i,:]$ if $i>0$, else 0
  \EndFor
\EndIf
\State \Return QR-orthonormalised $C_{\mathrm{out}}$
\end{algorithmic}
\end{algorithm}

\subsection{Measured cost of an SCF step}
\label{sec:res-cost}

In seven thread placements for the c56 twin, adding efficiency cores or running a second job
brought no speed benefit (Supplementary Sec.~S2 and Fig.~S1a). The low estimated arithmetic
intensity of FFTs suggests that memory bandwidth may limit performance on the two DDR5
channels~\cite{JEDEC2020,Williams2009,McCalpin1995}.
Every SCF step logged its wall time and the mean number $D$ of LOBPCG iterations per $k$-point.
Timing observations within a run are repeated measurements. We use the fits descriptively.
Least-squares fits of Eq.~\eqref{eq:tstep} to the 1311 steps after the first step of 35 runs at
$\Ecut=40$~Ha without the AFM projection, 268 of them from the c126 Zn cell, describe the steps well
($R^2=0.99$, 0.95 and 0.82 for c28, c56 and c112; Supplementary Sec.~S3, Table~S3 and Fig.~S1b). The
fitted cost of one LOBPCG iteration per spin-resolved $k$-point is 1.08, 7.26 and 55.7~s.
The factors of 6.7 and 7.7 per doubling correspond to $N^{2.75}$ and $N^{2.94}$,
consistent with an increasing contribution from cubic operations. Mean step times per
spin-resolved $k$-point were $\tau=12.4$, 79 and 562~s (Supplementary Fig.~S1c).
A first step from random orbitals, with $D\approx26$, cost 2--3.5 typical steps.
The c126 Zn cell averaged $\tau=636$~s. Its steps took 1.29--1.39 times as long as c112
steps at the same $D$, but required fewer eigensolver iterations on average
($\bar D=6.6$ against 8.2). At fixed $D$, the tighter preconditioner setting was
associated with an estimated 57~s longer step (about 4\,\%). The solver history and
stage of recovery also varied.

\subsection{Measured memory: working set and transient}
\label{sec:res-memory}

\begin{figure*}[t]
\centering
\includegraphics[scale=0.95]{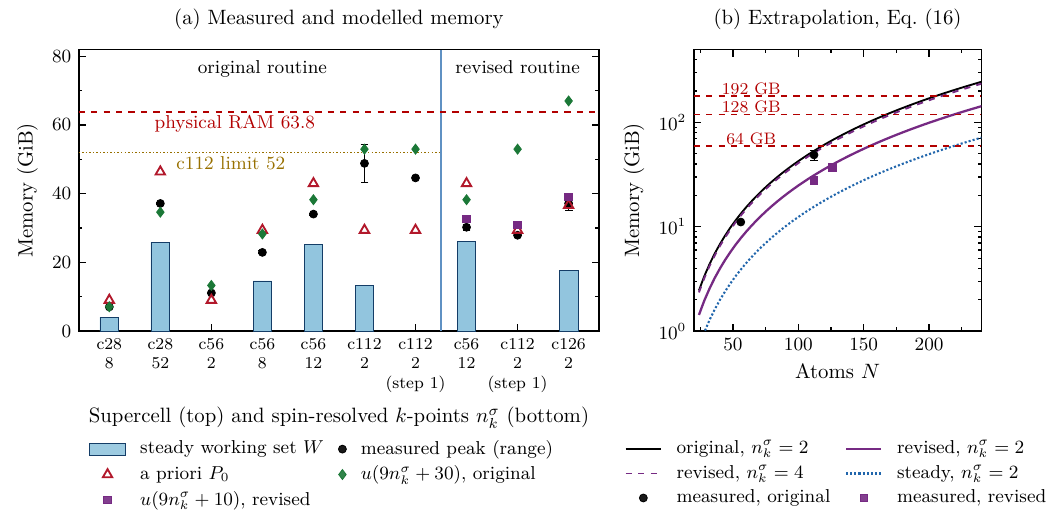}
\caption{Memory on the device. (a) Steady working set (bars; not measurable for single-step runs and
for the trial run c56, $\nks=2$) and peak resident memory (points with the range over all runs of the
configuration), with the original routine (left) and the revised routine of Sec.~\ref{sec:memfix} (right), compared with
the models $u(9\nks+30)$ and $u(9\nks+10)$ and with the a~priori model $P_0$ of
Eq.~\eqref{eq:memory0}. ``2 (step 1)'': matched first-step tests of the c112 twin
($\nks=2$) with either routine. Dotted line: 52~GiB limit set for the c112 calculations. (b) Model peak memory and steady working set against cell size, with the capacities of 64,
128 and 192~GB machines; measured peaks at $\nks=2$ for comparison (revised routine: c112 step 1 and
the c126 Zn cell).}
\label{fig:memory}
\end{figure*}

Two memory figures were logged after every step: the peak resident memory of the job and the free
physical memory of the machine, whose drop from before the job gives the steady working set $W$
(Fig.~\ref{fig:memory}a). In the block unit of Eq.~\eqref{eq:unit}, $W/(\nks u)=6.1$--7.8 for the
eight configurations without AFM projection where it can be measured, with either routine, so
$w\simeq7$ (least squares, 7.1). For planning we round the peaks of the original routine to
$P\simeq u(9\nks+30)$; on the series used to fit it, the deviations range from $-7$ to $+21$\,\%. At c112 the transient term
$30u\approx33$~GiB dominates. The steady working set is only 13~GiB, but the peak was 43--54~GiB in
nine runs of identical size, a spread set by the timing of garbage collection.

The peak occurs in the first SCF step, during the diagonalisation of the second spin block; a
diagnostic c112 run failed there with \code{OutOfMemoryError} in \code{interpolate_kpoint} and
\code{ortho_qr}. The c112 series therefore ran with a fixed 32~GiB page file as a precaution, and the
production c112 twin peaked at 49.7~GiB resident and 65.7~GiB committed (Supplementary Sec.~S4). The
a~priori model, Eq.~\eqref{eq:memory0}, had predicted 29.4~GiB for every c112 job, a factor of 1.85
below the largest measured peak, while it had \emph{over}estimated the peaks of the c28 and c56 jobs
with $\nks\ge8$ by 24--26\,\%: calibrated on jobs with many $k$-points, it misses the
$k$-independent transient that dominates when $\nks$ is small.

\paragraph*{Effect of the revised initialisation} A repeat of the first step of the c112 twin, with garbage
collection after each block, located the transient and measured its removal
(Fig.~\ref{fig:memory}a, ``step 1''). With the original routine, the peak resident memory rose from 26.0~GiB
at the end of the first spin block to 44.6~GiB at the start of the second, while the free memory
fell from 36.9 to 5.2~GiB. With the revised routine, the peak was 27.9~GiB and 32.7~GiB remained free.
The reduction was 16.70~GiB (37.4\,\%). The energies agreed
to the printed precision ($-5402.485580000$~Ha). Both tests took 75 LOBPCG iterations in the
first block and 51 or 52 in the second. Step times were 5420.7 and 5423.6~s.
Both tests transferred between spins at the same $\bk$, so the revised routine
used direct copying followed by QR. We ran one test per routine. The 16.70~GiB
difference in process peaks depends on the lifetimes of other arrays and need
not equal the 27.55~GiB buffer. The two first steps took essentially the same time.

At $\nks=12$ the c56 peaks were 33.8--34.4~GiB before and 29.4--31.1~GiB after
the change. The jobs differed in other respects, so we isolated the two transfer paths
in a separate benchmark below. With $\alpha=9$ kept, the 12 runs at $\nks=2$ with
the revised routine give $\beta=6.7$--10.2 and the two c56 runs $\beta\le4$. The model
$P\simeq u(9\nks+10)$ covers all but one FSM run, whose peak it underestimates
by 0.6\,\% (39.35 against 39.10~GiB).

For the 126-atom cell, the model for the original routine predicts 67.0~GiB, more than the 63.8~GiB of the
machine. With the revised routine, the twin peaked at 34.5--35.9~GiB in three runs and the Zn cell at
35.0--39.4~GiB in eight, against 39.1~GiB from $u(9\nks+10)$. At least 12~GiB of RAM stayed free
at the recorded steps. The four follow-up calculations of Sec.~\ref{sec:res-technical} peaked at
30.7--32.0~GiB, with at least 24.5~GiB free at the recorded steps. Free RAM, process peak
resident memory and system-wide committed
memory measure different quantities. A resident peak alone cannot establish that no paging occurred.

\paragraph*{Orbital transfer in isolation} We compared both paths of
Algorithm~\ref{alg:interp} with a reconstruction of dense staging, including the
same QR orthonormalisation in each timing (Supplementary Sec.~S4, Table~S4).
The 12 single-thread CPU tests used small synthetic blocks, on grids of $24^3$ and $32^3$ points
with 8 or 32 bands, and three transfers.
All relative subspace residuals were below $6\times10^{-16}$. Direct copying between
opposite spins gave speedups of $1.37$--$3.12\times$ and the index map between
partially overlapping bases gave $1.63$--$3.82\times$, using ratios of median times.
Timing varied across repetitions. The reduction in median bytes allocated by Julia
was more consistent, at 80.5--82.6\,\% across the 12 cases. These measures cover
one transfer including QR. The first-step process peak and time to SCF convergence
depend on other operations as well.

\section{\texorpdfstring{Verified self-consistency for stalled DFT+$U$ supercells}{Verified self-consistency for stalled DFT+U supercells}}
\label{sec:scf}

\subsection{The SCF as a joint fixed point of density and occupations}
\label{sec:joint}

Self-consistency is a fixed-point problem: given an input density $\rho$ and input occupation
matrices $\nmat$, diagonalising $\hat H_\sigma[\rho,\nmat]$ and filling the levels by
Eq.~\eqref{eq:occ} yields an output density $F_\rho(\rho,\nmat)$ and output matrices
$F_{\nmat}(\rho,\nmat)$. DFTK's standard SCF mixes only the density and takes $\nmat$ from the last
diagonalisation, which in metallic DFT+$U$ can sustain oscillations between occupation patterns.
Other codes mix both; Quantum ESPRESSO, for example, includes the Hubbard occupation matrices in the
vector that its density mixer updates~\cite{Giannozzi2009}. We accelerate the stacked variable
\begin{align}
\mathbf{x}&=\begin{pmatrix}\sqrt{\Delta V}\,\mathrm{vec}\,\rho\\ \mathrm{vec}\,\nmat\end{pmatrix},\nonumber\\
\mathbf{g}(\mathbf{x})&=\begin{pmatrix}\sqrt{\Delta V}\,\mathrm{vec}\bigl[\rho+\mathcal{P}(F_\rho-\rho)\bigr]\\
\mathrm{vec}\,F_{\nmat}\end{pmatrix},
\label{eq:joint}
\end{align}
where $\Delta V$ is the volume per grid point, so that the density block carries the $L^2$ norm,
and $\mathcal{P}$ is the LDOS preconditioner of Herbst and Levitt~\cite{HerbstLevitt2021}, which
inverts a model dielectric operator built from the local density of states at $\eF$ and generalises
Kerker damping~\cite{Kerker1981} to inhomogeneous metals. DFTK applies $\mathcal{P}$ by solving the
model dielectric equation with GMRES~\cite{SaadSchultz1986}. The default relative tolerance is
$10^{-2}$ with at most 20 Krylov vectors. Later c126 Zn runs used $10^{-6}$ and up to 40
vectors (Sec.~\ref{sec:fsm}). With $\mathbf{s}=\mathbf{g}(\mathbf{x})-\mathbf{x}$, iterates are updated by
Anderson acceleration~\cite{Anderson1965,Pulay1980,WalkerNi2011} with a fixed damping $\alpha=0.3$,
which avoids the trial diagonalisations of an adaptive line search~\cite{HerbstLevitt2022}, and a
history of at most $m=10$ iterates that, following Chupin \emph{et al.}~\cite{Chupin2021}, drops
iterates with $\|\mathbf{s}_i\|>10^4\min_j\|\mathbf{s}_j\|$ and keeps the condition number of the
least-squares matrix below $10^6$. For an invertible model dielectric operator applied
through an exact solve, $\mathbf{s}=0$ is equivalent to $\rho=F_\rho$ and $\nmat=F_{\nmat}$.
In practice we test both raw residuals directly.
By default convergence requires $\|F_\rho-\rho\|_{L^2}<\tau_\rho=10^{-8}$ and
$\|F_{\nmat}-\nmat\|_{\mathrm{F}}<\tau_{n}=10^{-9}$. The orbitals are obtained by
LOBPCG~\cite{Knyazev2001} with a tolerance that tightens with the density residual (Supplementary
Table~S1).

\subsection{Verification by an ordinary SCF restart}
\label{sec:certify}

Linearised response calculations can yield a~posteriori error estimates for
plane-wave observables~\cite{Cances2022}. Here we test the consistency of the joint
solution with an unrestricted SCF step at the chosen discretisation. We restart
$(\rho^\star,\psi^\star,\nmat^\star)$ in DFTK's standard density-mixing SCF with
an initial diagonalisation tolerance of $10^{-10}$, a maximum of six steps and
the default acceptance conditions
\begin{equation}
\|F_\rho-\rho\|^{(\mathrm{v})}_{L^2}<\tau_{\mathrm{v}}=5\times10^{-8},\quad
\bigl\|\nmat^{(\mathrm{v})}-\nmat^\star\bigr\|_{\mathrm{F}}<10^{-7}.
\label{eq:certify}
\end{equation}
Sixteen checks of the main series used these limits. The reproducibility test used
$\tau_{\mathrm{v}}=10^{-8}$ and the three projected main-series twins used a one-step
release at $10^{-7}$, retaining the $10^{-7}$ occupation limit. For Zn at c112 and c126
the limits were $5\times10^{-6}$ for density and $10^{-4}$ for occupation change.
Both joint limits were $10^{-6}$ at c112 and $10^{-7}$ for the final c126 Zn runs.

All accepted checks passed on the first step. For a joint output $\mathbf{y}$,
this step measures $F(\mathbf{y})-\mathbf{y}$. We save the ordinary output
$F(\mathbf{y})$ and use it for the reported observables. A one-step pass leaves
the residual at this saved output and the stability of further iteration untested.

For five orbitals and two spins, Cauchy--Schwarz bounds the change of a site's projected
moment in $\muB$ by $\sqrt{10}\|\Delta\nmat\|_{\mathrm F}$. The $10^{-4}$ limit permits
$3.16\times10^{-4}\,\muB$. The largest observed change in occupation norm,
$6.12\times10^{-6}$, gives $1.94\times10^{-5}\,\muB$. This bounds the change during
verification only. The error relative to an exact fixed point remains unknown.

\paragraph*{Amplification of the first check step}
For an unprojected joint step let $\mathbf{x}^\star$ denote the last input. DFTK
returns the output $F(\mathbf{x}^\star)$, which starts the check. In the same scaled
coordinates as the joint iteration, define the raw residual independently of the
mixing residual $\mathbf{s}$. For a smooth map near a fixed point $\mathbf{x}_{\mathrm{fp}}$,
$\mathbf{r}(\mathbf{x})=F(\mathbf{x})-\mathbf{x}\approx
(\mathsf{J}_F-\mathbb{I})(\mathbf{x}-\mathbf{x}_{\mathrm{fp}})$, with $\mathsf{J}_F=\partial
F/\partial\mathbf{x}$, and $F(\mathbf{x}^\star)-\mathbf{x}_{\mathrm{fp}}\approx\mathsf{J}_F
(\mathbf{x}^\star-\mathbf{x}_{\mathrm{fp}})$. The first residual of the check is therefore
\begin{equation}
\mathbf{r}^{(\mathrm{v})}_1=\mathbf{r}\bigl(F(\mathbf{x}^\star)\bigr)\approx\mathsf{J}_F\,\mathbf{r}^\star ,
\label{eq:amplify}
\end{equation}
where $\mathbf{r}^\star=F(\mathbf{x}^\star)-\mathbf{x}^\star$. This first-order
relation assumes the same raw map in both evaluations. Changes in diagonalisation
accuracy can add an error, and releasing a symmetry projection can introduce components
outside the projected subspace. For the common map, the density component is
\begin{equation}
r^{(\mathrm{v})}_{\rho,1}\approx\mathsf{J}_{\rho\rho}\,r^\star_\rho+\mathsf{J}_{\rho\nmat}\,r^\star_{\nmat},
\label{eq:amplify2}
\end{equation}
with $\mathsf{J}_{\rho\rho}=\partial F_\rho/\partial\rho$ and
$\mathsf{J}_{\rho\nmat}=\partial F_\rho/\partial\nmat$. In a metal the Hartree
kernel $4\pi/|\bG|^2$ can amplify long-wavelength charge modes. The preconditioner
suppresses this charge sloshing during joint iteration~\cite{HerbstLevitt2021}.
The second term couples the occupation residual to Cu $3d$ states through
Eq.~\eqref{eq:VU}. The ordinary check recomputes $\nmat$ from the orbitals at each
step without occupation mixing. For a residual along an eigenvector of $\mathsf{J}_F$,
the first-order gain in the joint norm is the modulus of its eigenvalue. A soft
magnetic mode with eigenvalue near one can therefore decay slowly~\cite{Barat2026}.
We did not compute $\mathsf{J}_F$. The density ratio alone cannot identify a mode
or separate the two terms.

Figure~\ref{fig:c126}d uses the empirical density ratio
$A_\rho=\|r_{\rho,1}^{(\mathrm{v})}\|_{L^2}/\|r_\rho^\star\|_{L^2}$.
Among the accepted main-series calculations other than c126 Zn, the ratios ranged from 0.17 to
8.46. For c126 Zn the failed attempt gave about 19.0 and the accepted retry 19.5,
although their final density residuals differed by a factor of 10.7. This agreement
is consistent with similar residual directions. Equation~\eqref{eq:amplify2}
also shows why a different direction or relative occupation error can change the ratio.

As a retrospective test, use only the failed attempt to estimate a joint density
target. Dividing the check limit $5\times10^{-6}$ by 19 gives $2.63\times10^{-7}$.
The retry used $10^{-7}$ for both joint limits. Its achieved density residual of
$8.33\times10^{-8}$ would give a first check of $1.58\times10^{-6}$ at the earlier
gain, about 2.7\,\% below the recorded $1.63\times10^{-6}$. In the follow-ups
(Sec.~\ref{sec:res-technical}), the ratios were 1.6 and 4.0 for the twins and
15.5 and 10.1 for the Zn cells. An observed gain can guide a retry. Guaranteeing
a future tolerance would require an upper bound on that gain. We therefore check
the density and occupation change separately (Supplementary Sec.~S5).

\subsection{Spin--translation symmetry projection for Zn-free twins}
\label{sec:afm}

The Zn-free twins are invariant under the operation $T$ that combines the host translation
$\mathbf{t}=(a,0,0)$, which exchanges the Cu sublattices, with spin reversal,
$(T\rho)_\sigma(\br)=\rho_{\bar\sigma}(\br-\mathbf{t})$ and
$(T\nmat)^{I\sigma}=\nmat^{\pi^{-1}(I)\,\bar\sigma}$, where $\pi$ is the induced permutation of Cu
sites. In a c112 twin that reached a joint density residual of about $10^{-6}$, the
ordinary restart diverged. Its residual grew about 3.4-fold per step as a sublattice
asymmetry of $1.1\times10^{-4}\,\muB$ per Cu grew. We solved the c112 and c126 twins on the symmetric
subspace: the projector $\Pi_{\mathcal{G}}=|\mathcal{G}|^{-1}\sum_{k}T^k$ onto the cyclic group
$\mathcal{G}=\{T^k\}$, of order 4 in c112 and 6 in c126, is applied to $\rho$ and $\nmat$ before
each Hamiltonian build. The convergence test uses the \emph{unprojected} output, and acceptance
requires one unrestricted ordinary step (the ``release'') to stay below $10^{-7}$ in both the
density residual and the occupation change.

\subsection{Continuation, stall detection and checkpoints}
\label{sec:continuation}

Near a fixed point $\mathbf{x}_{\mathrm{fp}}$ the mixing residual is approximately linear,
$\mathbf{s}(\mathbf{x})\approx-(\mathbb{I}-\mathsf{J})(\mathbf{x}-\mathbf{x}_{\mathrm{fp}})$ with
$\mathsf{J}=\partial\mathbf{g}/\partial\mathbf{x}$, and damped iteration multiplies the error by
$\mathbb{I}-\alpha(\mathbb{I}-\mathsf{J})$ per step, so a soft mode ($0<\lambda\ll1$ for an
eigenvalue $\lambda$ of $\mathbb{I}-\mathsf{J}$) contracts by only $1-\alpha\lambda\approx1$ per
step. Anderson acceleration can reduce the influence of isolated slow modes while its history
samples the linear regime~\cite{WalkerNi2011}. A trajectory that crosses between different magnetic
configurations can leave that regime. In the Zn cells, spin transfer at fixed $N$ is a
candidate slow mode. At a single star a gap in one channel can pin $M$ near a rung of Eq.~\eqref{eq:ladder}. Once both channels become metallic, $M$ can drift. We did not
compute the eigenmodes of $\mathsf{J}$, and the wider-width c126 run also shows a residual
plateau at nearly constant $M$ (Supplementary Sec.~S7). When a twin start stalled, we tried
\emph{continuation} from a converged Zn state of the same cell at another $k$-set ($\rho$
and $\nmat$ only, $\rho$ rescaled to $N$). From step 40 on, a stall criterion stops a run, keeping its
checkpoint, if the best density residual of the last 25 steps exceeds both half the best residual
before them and $100\,\tau_\rho$. A Zn cell without a second converged $k$-set, such as c126, has
nothing to continue from; Sec.~\ref{sec:fsm} gives the alternative.

\paragraph*{Checkpoints of the mixed iterate} DFTK's checkpoint callback stores the \emph{output}
of a step, $F(\mathbf{x}_k)$, so a resume feeds this output back as the next input: one undamped
and unpreconditioned step. Its effect depends on the raw SCF map. Resuming the stalled
c126 Zn cell this way raised its energy by 29~Ha and its density residual from 0.049 to 1.19, at a
cost of about 20 steps or 5.5~h. The revised solver atomically saves the mixed density and
Hubbard occupations of $\mathbf{x}_{k+1}$ after each step. On resumption it restores these
quantities and rebuilds the orbitals and Anderson history. In a c126 production run the
resumed density residual was $8.934\times10^{-7}$, compared with $8.935\times10^{-7}$ at the
same iterate before interruption.

\subsection{Fixed spin moment for a stalled Zn cell}
\label{sec:fsm}

Barat \emph{et al.} showed that a small dielectric eigenvalue can slow SCF convergence near a
magnetic transition in ferromagnets~\cite{Barat2026}. In the ECCO Zn cell we remove spin transfer
from the SCF by prescribing the total moment. In the classic fixed-spin-moment (FSM)
formulation~\cite{SchwarzMohn1984,Moruzzi1986} the two spin channels are filled with separate Fermi
levels,
\begin{equation}
f_{n\bk\sigma}=\tfrac12\erfc\Bigl(\frac{\varepsilon_{n\bk\sigma}-\varepsilon^{\sigma}_{\mathrm{F}}}{\sigma}\Bigr),\qquad
\sum_{\bk n}w_{\bk}f_{n\bk\sigma}=\frac{N\pm M}{2},
\label{eq:fsm}
\end{equation}
with the upper sign for $\sigma={\up}$. The self-consistent free energy becomes a function
$\mathcal{F}(M)$ of the prescribed moment, whose derivative is half the difference of the two Fermi
levels and whose stationary point is the root of a scalar function,
\begin{equation}
\frac{\dd\mathcal{F}}{\dd M}=\frac{\varepsilon^{\up}_{\mathrm{F}}-\varepsilon^{\dn}_{\mathrm{F}}}{2},\qquad
h(M)=M_{\mathrm{KS}}(M)-M=0 ,
\label{eq:fsmroot}
\end{equation}
where $M_{\mathrm{KS}}$ is the moment obtained when the converged eigenvalues at fixed $M$ are
filled with one common Fermi level. At $h=0$ the two Fermi levels coincide and the constrained
state solves the unconstrained equations, while at fixed $M$ the joint SCF of Sec.~\ref{sec:joint}
excludes transfer between spin channels. A safeguarded secant search for $h=0$ stores the
orbitals and checkpoint of each point. At convergence or the point limit, we release the last
point into the unconstrained joint SCF. A successful release seeds a separate production
calculation subject to the ordinary restart (Sec.~\ref{sec:certify}). Free energies and
Fermi-level differences provide two local estimates of $\kappa=\dd^2\mathcal{F}/\dd M^2$.

\paragraph*{Accuracy of the preconditioner solve} The first FSM run of the c126 Zn cell used
DFTK's GMRES tolerance of $10^{-2}$ and an Anderson history of 10; the runs that converged used a
tolerance of $10^{-6}$, with up to 40 Krylov vectors, and a history of 20. Anderson acceleration
estimates the inverse Jacobian from differences of preconditioned residuals,
$\mathbf{s}_i-\mathbf{s}_k$. Along a soft mode these differences
may be obscured by errors in the inner solve. The GMRES tolerance, iteration allowance
and Anderson history changed together, so their separate effects remain undetermined.

\subsection{Recovery of the stalled 126-atom Zn cell}
\label{sec:res-c126}

\begin{figure*}[t]
\centering
\includegraphics{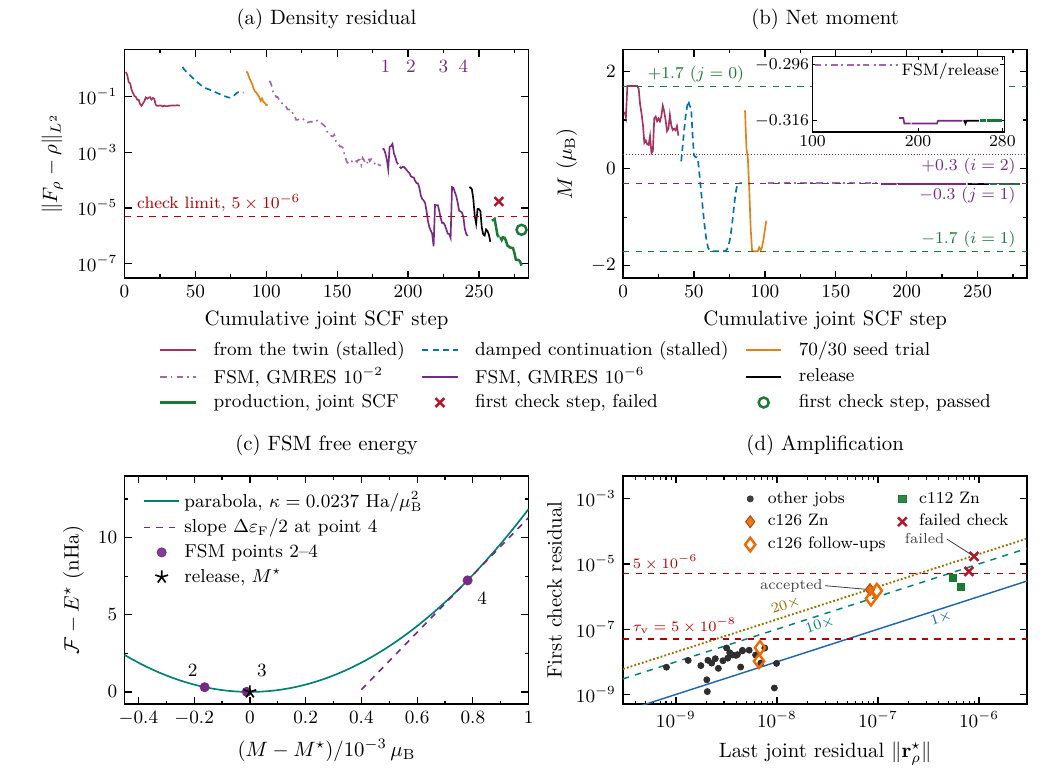}
\caption{Recovery of the 126-atom Zn cell. Panels (a) and (b) show the density residual
and net moment against cumulative joint SCF step. The twin start (magenta) and damped
continuation (blue dashed) stopped at steps 40 and 85. We leave gaps there because
the stall criterion stopped the run before the full residual records were written.
The 70/30 trial (orange) precedes the FSM runs (purple dash-dot for GMRES tolerance
$10^{-2}$, solid for $10^{-6}$, points 1--4), release (black) and production (green).
The first ordinary check is marked at the preceding joint step, 264 for the failed
attempt (cross) and 280 for the successful refinement (circle). Later ordinary steps
are excluded. The red dashed line gives the check limit. In (b), horizontal lines mark
Eq.~\eqref{eq:ladder}, FSM traces show prescribed moments and the inset enlarges
steps 100--280. (c) FSM free energy against the fixed
moment near the released moment $M^\star$ (Supplementary Table~S8). (d) Density residual
on the first ordinary step against the final joint density residual for 23 accepted records,
five successful trials, two failed checks and the four follow-up calculations of
Sec.~\ref{sec:res-technical} (open diamonds). The labels identify the two c126 Zn
attempts. The solid blue, dashed teal and dotted ochre guides show ratios of 1, 10
and 20. Horizontal red lines mark two check limits. Supplementary Sec.~S5 gives
the data sources and the precision of these ratios.}
\label{fig:c126}
\end{figure*}

Started from its converged twin, the c126 Zn cell stalled like the c112 cell on set kA, but worse
(Fig.~\ref{fig:c126}a,b). Its moment sat at the half-metallic value $+1.700\,\muB$ in steps 3--10,
fell to $+0.32\,\muB$ and was pulled back by the Anderson step to $+0.68$--$1.29\,\muB$, with the
density residual at 4.5--$4.8\times10^{-2}$, until the stall criterion stopped the run after step 40. A
continuation with plain damped mixing, which began with the undamped step of the output checkpoint,
moved the moment through the other half-metallic value, $-1.700\,\muB$ (steps 24--31), to
$-0.30\,\muB$ and stalled at a best residual of $9.3\times10^{-2}$. No Zn state of another $k$-set
existed to continue from. At c126 a 70/30 blend of the stalled states reached only $5.0\times10^{-2}$ in 16 steps. After 101 steps
and about 35~h the cell was set aside unconverged.

The FSM reopened it (Supplementary Table~S8). A first FSM run at the last moment of the damped run,
$M=-0.2964\,\muB$, with DFTK's default preconditioner solve, stayed at a density residual of
3--$6\times10^{-4}$ for the last 25 of its 80 steps; filling its eigenvalues with one Fermi level
gave $M_{\mathrm{KS}}=-0.31475\,\muB$, where the next run, with the tight solve (Sec.~\ref{sec:fsm}),
placed point 1. All four inner solves passed. Point 3 gave the smallest mismatch,
$|h|=1.24\times10^{-5}\,\muB$, above the outer target of $10^{-6}\,\muB$.
At the four-point cap the search released point 4 (Supplementary Sec.~S5).
The unconstrained SCF then converged in 16 steps to $M^\star=-0.31632613\,\muB$ and
a Gaussian-smearing free energy $E^\star=-6097.438577121831$~Ha. The moment is within
$2\times10^{-6}\,\muB$ of the interpolated root between points 3 and 4. A quadratic
estimate from the energies at points 2 and 4 and a separate estimate from the slope
at point 4 both give $\kappa\approx0.024$~Ha$/\muB^2$ (Fig.~\ref{fig:c126}c and
Supplementary Sec.~S5). The positive curvature suggests a local minimum along $M$
on this branch. The energy differences close to the released state are too small to
establish the curvature precisely.

The production job started from the release state, without orbitals. Its joint SCF reached the c112
limit of $10^{-6}$ in 6 steps, at $8.94\times10^{-7}$, but the check began at $1.70\times10^{-5}$,
19 times higher, and grew by a factor of 1.4--2 per step to $2.0\times10^{-4}$ while the energy rose
and the occupation change reached $4.1\times10^{-4}$. In the ordinary check DFTK recomputes
occupations from the orbitals. The data do not isolate the cause of the subsequent growth.
The re-run continued from the mixed checkpoint with joint limits of $10^{-7}$. Its 16 joint steps reached
$8.33\times10^{-8}$ and $2.31\times10^{-8}$, and the check passed in one step at
$1.63\times10^{-6}$, or 19.5 times the last joint residual (Fig.~\ref{fig:c126}d), with an
occupation change of $2.7\times10^{-6}$. The verified state differs from the release by
$1.8\times10^{-11}$~Ha and $4.6\times10^{-7}\,\muB$.

The verified state lies on the $j=1$ rung of Eq.~\eqref{eq:ladder}, with one doped electron plus a
smearing tail in the spin-down channel (Sec.~\ref{sec:res-doping}), whereas the c112 cells lie on
the $j=0$ rung; on its way the SCF visited the $+1.7$ and $-1.7$ rungs (Fig.~\ref{fig:c126}b).
Whether it is the ground state of this cell is not established, since no converged state on another
rung exists to compare energies with. The follow-up calculations of Sec.~\ref{sec:res-technical}
continued from this state at a second star and a wider width and stayed on the $j=1$ rung. They
test its persistence, not its uniqueness.

\subsection{Unrestricted restart results}
\label{sec:res-cert}

The 23 accepted calculations of the main series comprise 11 matched pairs and one reproducibility test (Supplementary
Table~S6). Each accepted restart passed on its first step under its assigned limits.
The 19 calculations at the default joint limits and the reproducibility test reached joint
residuals of at most $9.91\times10^{-9}$ (density) and $9.95\times10^{-10}$ (occupations), with
occupation changes of at most $3.8\times10^{-8}$ in the check. The two c112 Zn cells reached
$5.5\times10^{-7}$ and $6.6\times10^{-7}$, with occupation changes of $6.1\times10^{-6}$ and
$3.3\times10^{-6}$, and the c126 Zn cell $8.3\times10^{-8}$ and $2.3\times10^{-8}$, with
$2.7\times10^{-6}$. The AFM-projected twins of c112 and c126 passed the release test with raw
residuals of $2.6\times10^{-8}$, $2.8\times10^{-9}$ and $9.2\times10^{-9}$, and their net moments
vanish to $10^{-9}\,\muB$. A repeat of a calculation from an earlier machine and a second starting state for the c56
$4\times4\times1$s Zn cell reproduced energies to $3.4\times10^{-11}$ and $1.3\times10^{-12}$~Ha
(Supplementary Sec.~S6). Continuation recovered two stalled Zn targets. Two c56 shifted-mesh
trials took 44 and 45 steps. Refinement from one trial seed took a further 16 steps. At c112,
the kA run took 41 steps from the kB solution (Supplementary Fig.~S3). The starting states
and prior computational costs differed. Of 142 automated checks with a pass criterion, 124 passed (Supplementary Table~S10). Nine failures
arose when the three large Zn calculations were assessed
against common, stricter residual and occupation-change thresholds. Nine concerned sampling,
reference or model comparisons. A further 20 entries were descriptive and one c126 comparison
was missing (Supplementary Sec.~S6).

Four follow-up calculations, a twin and a Zn cell at kC and at kA with $\sigma=0.005$~Ha
(Sec.~\ref{sec:res-technical}), passed their first restart under the c126 limits. The twins
released with raw residuals of $1.0\times10^{-8}$ and $2.7\times10^{-8}$. The Zn cells reached
joint density residuals of $9.7\times10^{-8}$ and $8.5\times10^{-8}$ and passed their checks at
$1.5\times10^{-6}$ and $8.7\times10^{-7}$, with occupation changes of $2.5\times10^{-6}$ and
$1.4\times10^{-6}$. Like the main-series c126 Zn cell, both would fail these common, stricter bounds on
the joint residuals and the occupation change, whereas the twins would pass them. These
calculations are reported separately from the 23 main-series calculations and the 142 automated checks
(Supplementary Sec.~S7, Table~S11 and Fig.~S4).

\section{Zn in electron-doped ECCO}
\label{sec:zn}

\subsection{Local fingerprint of Zn}
\label{sec:res-local}

\begin{figure*}[t]
\centering
\includegraphics[width=0.98\textwidth]{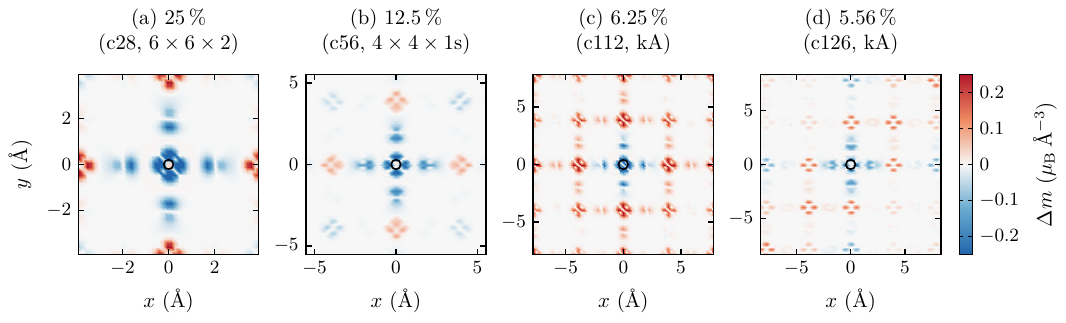}
\caption{Zn-induced change of the spin density, $\Delta m=m^{\mathrm{Zn}}-m^{\mathrm{tw}}$, in the
CuO$_2$ plane through the Zn (open black circle), over one supercell area centred on the Zn
(periodically tiled for the $45^\circ$-rotated c56 and c126 cells); Cu sites lie on the square
lattice of spacing $a=3.91$~\AA{} through the origin. The diverging colour scale is clipped at
$\pm0.25\,\muB$\,\AA$^{-3}$ (the removed Cu $3d_{x^2-y^2}$ lobes $0.33$--$0.37$~\AA{} from the Zn
nucleus reach $-2.14$ to $-2.18\,\muB$\,\AA$^{-3}$); red marks a gain of spin-up density,
blue a gain of spin-down density and white $\Delta m\approx0$. Panels (c) and (d) compare
calculations with 1042.4 and 1043.4 electrons (112 atoms) and 1172.7 and 1173.7 electrons (126
atoms).}
\label{fig:dmap}
\end{figure*}

In the one-Zn series at $U=7$~eV, 40~Ha and $\sigma=0.003$~Ha, the projected Zn $3d$
occupation is 9.9106--9.9158 (Table~\ref{tab:local}). The Zn sphere contains
$0.809$--$0.821\,e$ more valence charge than the corresponding Cu sphere in the twin
and carries a small moment ($-0.012$ to $-0.021\,\muB$). The aligned occupied Zn $3d$
level lies 0.94--1.11~eV below the Cu level. At c126 this difference is $-1.108$~eV,
0.146--0.170~eV deeper than at c112. Cell size, geometry, sampling and spin population
all change in this comparison, precluding a separate estimate of finite-size error.
The four O2 neighbours gain $+0.010$ to $+0.015\,e$ and acquire moments
of $-0.036$ to $-0.050\,\muB$. The Cu moments respond more strongly: the spin-down Cu next to Zn lose
$0.082\,\muB$ at 25\,\%, $0.026$--$0.041\,\muB$ at 12.5\,\%, $0.153$--$0.166\,\muB$ at 6.25\,\% and
$0.043\,\muB$ at 5.56\,\%. At 6.25\,\% the spin-up Cu gain
$0.045$--$0.101\,\muB$. At 5.56\,\% the mean spin-up Cu moment increases by
$0.028\,\muB$ in the second shell and decreases by $0.031\,\muB$ in the third
(Fig.~\ref{fig:dmap}). These changes accompany the reversal of the cell moment
between 6.25 and 5.56\,\% (Sec.~\ref{sec:res-doping}).

\begin{table*}[t]
\caption{Local fingerprint of one Zn and the spin-resolved doping. Twin differences of the sphere
quantities of Sec.~\ref{sec:observables}; aligned levels from Eq.~\eqref{eq:align}; $\delta N_\sigma$
from Eq.~\eqref{eq:split}. HOMO$_\dn$ and LUMO$_\dn$ denote the spin-down levels closest to
$\eF$ from below and above at the sampled $k$-points. The 37.5\,\% column (three Zn in c56,
shifted $2\times2\times2$ mesh) is from an earlier calculation and shown for the trend. At 5.56\,\% the
spin-down channel holds one doped electron [$j=1$ in Eq.~\eqref{eq:ladder}].}
\label{tab:local}
\scriptsize
\centering
\setlength{\tabcolsep}{3.5pt}\resizebox{\textwidth}{!}{\begin{tabular}{lcccccccccc}
\toprule
 & 37.5\,\% & 25\,\% & \multicolumn{4}{c}{12.5\,\% (c56)} & \multicolumn{2}{c}{6.25\,\% (c112)} & 5.56\,\% \\
Quantity & c56, $2\times2\times2$s & c28, $6\times6\times2$ & kA & kB & $4\times4\times1$s & kA, $\sigma=5$\,mHa & kA & kB & c126, kA \\
\midrule
Zn $3d$ count & 9.918 & 9.916 & 9.915 & 9.915 & 9.916 & 9.915 & 9.911 & 9.911 & 9.916 \\
Zn $d_{x^2-y^2}$ count & 1.966 & 1.964 & 1.963 & 1.964 & 1.964 & 1.964 & 1.959 & 1.959 & 1.964 \\
$\Delta q_{\mathrm{Zn}}$ ($e$) & $+0.816$ & $+0.814$ & $+0.810$ & $+0.809$ & $+0.810$ & $+0.810$ & $+0.819$ & $+0.821$ & $+0.813$ \\
$\mu_{\mathrm{Zn}}$ ($\muB$) & $-0.024$ & $-0.020$ & $-0.020$ & $-0.021$ & $-0.021$ & $-0.020$ & $-0.013$ & $-0.012$ & $-0.020$ \\
$\Delta\varepsilon_{\mathrm{Zn-Cu}}$ (eV) & $-0.867$ & $-0.962$ & $-1.083$ & $-1.096$ & $-1.086$ & $-1.082$ & $-0.962$ & $-0.938$ & $-1.108$ \\
$\Delta\eF$, aligned (eV) & $+0.742$ & $+0.139$ & $+0.196$ & $+0.194$ & $+0.202$ & $+0.185$ & $-0.040$ & $-0.056$ & $+0.027$ \\
\midrule
$\delta N_\up$ ($e$) & 1.200 & 0.600 & 0.886 & 0.827 & 0.769 & 0.881 & 2.358 & 2.385 & 1.692 \\
$\delta N_\dn$ ($e$) & 0.000 & 0.000 & 0.314 & 0.373 & 0.431 & 0.319 & 0.042 & 0.015 & 1.008 \\
$M/n_{\mathrm{Zn}}$ ($\muB$) & $-0.600$ & $-0.400$ & $-0.428$ & $-0.546$ & $-0.663$ & $-0.437$ & $+1.316$ & $+1.370$ & $-0.316$ \\
$M_{\mathrm{hm}}/n_{\mathrm{Zn}}=x/c-1$ ($\muB$) & $-0.600$ & $-0.400$ & $+0.200$ & $+0.200$ & $+0.200$ & $+0.200$ & $+1.400$ & $+1.400$ & $+1.700$ \\
HOMO$_\dn$ (eV) & $-0.66$ & $-0.60$ & $-0.023$ & $-0.053$ & $-0.002$ & $-0.025$ & $-0.690$ & $-0.664$ & $-0.231$ \\
LUMO$_\dn$ (eV) & -- & $+0.48$ & $+0.006$ & $+0.039$ & $+0.289$ & $+0.002$ & $+0.100$ & $+0.125$ & $+0.139$ \\
\bottomrule
\end{tabular}}
\end{table*}

\subsection{Spin-resolved doping and the moment ladder}
\label{sec:res-doping}

\begin{figure*}[t]
\centering
\includegraphics{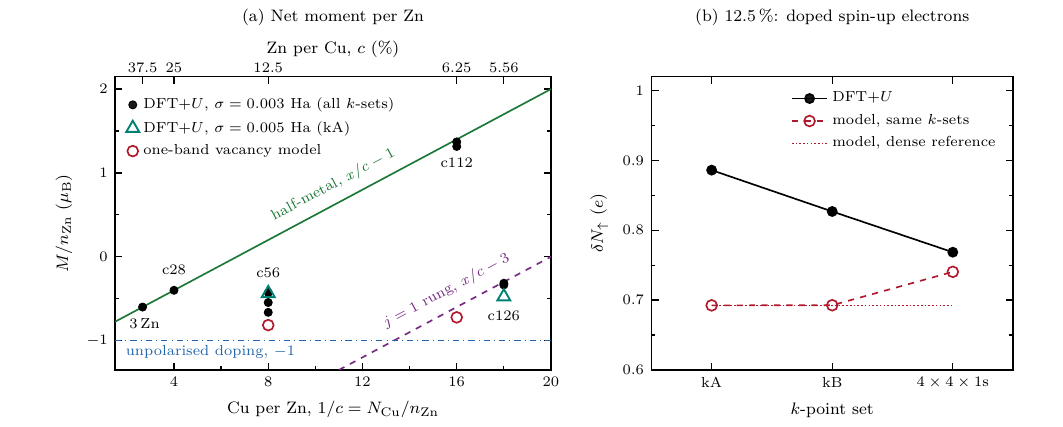}
\caption{(a) Net moment per Zn against Cu per Zn, $1/c=N_{\mathrm{Cu}}/n_{\mathrm{Zn}}$
(top axis: Zn concentration $c$), which linearises the ladder branches. Solid circles show all
DFT+$U$ $k$-sets at $\sigma=0.003$~Ha, including kC at 5.56\,\% and an earlier 3-Zn c56
calculation at 37.5\,\%. Triangles show kA at $\sigma=0.005$~Ha, and open circles the one-band
vacancy model on dense reference meshes. Cell labels mark the supercells; exact values for
each $k$-set and broadening are listed in Tables~\ref{tab:local} and~\ref{tab:followup}.
The green line gives the half-metallic limit of Eq.~\eqref{eq:halfmetal}, the purple dashed
line the $j=1$ rung of Eq.~\eqref{eq:ladder} and the blue dash-dotted line unpolarised doping.
(b) Doped spin-up electrons at 12.5\,\% from DFT+$U$ and the model used to design the sets.}
\label{fig:split}
\end{figure*}

Equation~\eqref{eq:split} converts the net moments into the spin split of the doped electrons
(Table~\ref{tab:local}, Fig.~\ref{fig:split}). At 25\,\% all doped electrons occupy the spin-up
channel; the spin-down channel is gapped by about 1~eV, and $M/n_{\mathrm{Zn}}$ equals $x/c-1=-0.4\,\muB$
to the reported precision for three $k$-meshes, two cut-offs and three values of $U$. At 6.25\,\% the spin-down channel is
again gapped at the sampled $k$-point, and $M=1.316$ (kA) and $1.370\,\muB$ (kB) fall just below
$M_{\mathrm{hm}}=1.4\,\muB$. To estimate the deficit we use the spin-down channel, which
has a level just above $\eF$, at $\varepsilon_L-\eF=0.0999$~eV (kA) and $0.1251$~eV (kB), and with
$\sigma=0.0816$~eV Eq.~\eqref{eq:occ} gives
\begin{align}
\text{kA:}\quad&\tfrac12\erfc(0.0999/0.0816)=0.0417,\\
\text{kB:}\quad&\tfrac12\erfc(0.1251/0.0816)=0.0151,
\label{eq:tailc112}
\end{align}
against $\delta N_\dn=0.0418$ and $0.0152$ from the densities. Using the archived
unrounded energies and width in Eq.~\eqref{eq:tail} gives absolute spin-down population
errors of $1.09\times10^{-4}$ and $9.65\times10^{-5}\,e$. The corresponding errors in
$M$ in $\muB$ are twice as large numerically. The shift of one edge accounts for most
of the kA--kB moment difference ($0.053\,\muB$).

At 5.56\,\% the sampled spin-down levels straddle a gap on the $j=1$ branch. The closest
levels below and above $\eF$ lie at $-0.2307$ and $+0.1385$~eV, respectively,
so the two-edge estimate is
\begin{equation}
\delta N_\dn\simeq1+\tfrac12\erfc(0.1385/0.0816)-\tfrac12\erfc(0.2307/0.0816).
\label{eq:tailc126}
\end{equation}
Evaluated at full precision, the
estimate is $1.008163\,e$ to six decimals, within $5.68\times10^{-10}\,e$ of the density
result. This gives $M=-0.31633\,\muB$. The spin-down population (587.008 electrons) exceeds
the spin-up population (586.692). A spin-up level 29~meV below $\eF$ is 31\,\% empty. The
126-atom cell thus sits near the $j=1$ rung of Eq.~\eqref{eq:ladder}, while the
112-atom cells lie near $j=0$. From c112 kA to c126 kA the added charge increases
by $0.30\,e$ and the spin-down share increases by $(1.00816-0.0418)\,e$.
Equation~\eqref{eq:split} gives $\Delta M\simeq[0.30-2(1.00816-0.0418)]\,\muB
=-1.633\,\muB$. This accounts for the sign change within the counting convention.
Cell geometry, Zn fraction and sampled points vary together, so this comparison
cannot isolate a sampling effect. At 12.5\,\% both channels are metallic,
$0.31$--$0.43$ of the $1.2$ doped electrons occupy the spin-down channel, and the moment
($-0.43$ to $-0.66\,\muB$) is far from $M_{\mathrm{hm}}=+0.2\,\muB$.

The 126-atom follow-up calculations stay on the $j=1$ rung (Sec.~\ref{sec:res-technical}). At kC
the first spin-down level above $\eF$ lies at $+0.1211$~eV, and Eq.~\eqref{eq:tail} reproduces
$\delta N_\dn=1.017957\,e$ to about $5\times10^{-9}\,e$. At kA with $\sigma=0.005$~Ha (136~meV)
the same level lies at $+0.1269$~eV, $0.93\sigma$ above $\eF$, and $\delta N_\dn=1.087997\,e$.
The two-edge estimate, $1.087794\,e$, then misses $2.0\times10^{-4}\,e$, almost all of it in the
next higher spin-down level. The precision quoted above therefore applies at the reference width only.

\subsection{Numerical parameters and Brillouin-zone sampling}
\label{sec:res-technical}

\begin{table*}[t]
\caption{Two continuations from the c126 kA pair at 0.003~Ha. Bold differences exceed
the stated limits, applied before rounding. Cu rows give mean projected $|m_I|$ for
each coordination group (site counts in parentheses). Rows below the line are
descriptive. LUMO$_\dn$ is the first sampled spin-down level above $\eF$.
See Supplementary Tables~S11--S13 and Fig.~S4.}
\label{tab:followup}
\scriptsize
\centering
\begin{tabular}{lcccccc}
\toprule
 & & kA & \multicolumn{2}{c}{kC} & \multicolumn{2}{c}{kA, $\sigma=0.005$~Ha} \\
\cmidrule(lr){4-5}\cmidrule(lr){6-7}
Quantity & Limit & value & value & difference & value & difference \\
\midrule
$\Delta q_{\mathrm{Zn}}$ ($e$) & 0.02 & $+0.81263$ & $+0.81232$ & $-0.00031$ & $+0.81253$ & $-0.00010$ \\
$\Delta\varepsilon_{\mathrm{Zn-Cu}}$ (eV) & 0.05 & $-1.10830$ & $-1.11153$ & $-0.00322$ & $-1.11010$ & $-0.00180$ \\
$M/n_{\mathrm{Zn}}$ ($\muB$) & 0.05 & $-0.31633$ & $-0.33591$ & $-0.01959$ & $-0.47599$ & $\mathbf{-0.15967}$ \\
$\delta N_\up$ ($e$) & 0.02 & 1.69184 & 1.68204 & $-0.00979$ & 1.61200 & $\mathbf{-0.07983}$ \\
Cu at $a$, spin-down (4) ($\muB$) & 0.01 & 0.30522 & 0.30525 & $+0.00003$ & 0.31122 & $+0.00600$ \\
Cu at $\sqrt2a$, spin-up (4) ($\muB$) & 0.01 & 0.37595 & 0.37457 & $-0.00138$ & 0.36873 & $-0.00722$ \\
Cu at $2a$, spin-up (4) ($\muB$) & 0.01 & 0.31710 & 0.31471 & $-0.00239$ & 0.31298 & $-0.00412$ \\
Other Cu, spin-down (5) ($\muB$) & 0.01 & 0.33844 & 0.33793 & $-0.00051$ & 0.34432 & $+0.00588$ \\
Twin Cu, mean ($\muB$) & 0.01 & 0.34841 & 0.34687 & $-0.00153$ & 0.34842 & $+0.00001$ \\
\midrule
Zn $3d$ count & -- & 9.91572 & 9.91580 & & 9.91605 & \\
$\delta N_\dn$ ($e$) & -- & 1.00816 & 1.01796 & & 1.08800 & \\
LUMO$_\dn$ (eV) & -- & $+0.1385$ & $+0.1211$ & & $+0.1269$ & \\
Cu at $a$, change from twin ($\muB$) & -- & $-0.04319$ & $-0.04163$ & & $-0.03720$ & \\
\bottomrule
\end{tabular}
\end{table*}

The precision needed in the cut-off, smearing width and $k$-point density depends on the
observable~\cite{Janssen2024,Nascimento2026}. At c28, raising $\Ecut$ from 40 to 50~Ha changes
the Cu moments by at most $5\times10^{-4}\,\muB$, the aligned level by $0.001$~eV and
$\Delta q_{\mathrm{Zn}}$ by $5\times10^{-4}\,e$ (Supplementary Table~S9).
On the matched $3\times3\times1$ grid the aligned levels at $U=5$, 7 and 9~eV are
$-1.728$, $-0.939$ and $-0.164$~eV. The $U$ dependence is considerably larger than the
sampling shift of 0.03838~eV between $3\times3\times2$ and $6\times6\times2$,
where $\Delta q_{\mathrm{Zn}}$ changes by $0.00375\,e$. At c56 kA, increasing $\sigma$ from
0.003 to 0.005~Ha shifts $\delta N_\up$ by $-0.0045\,e$ and $M$ by $-0.009\,\muB$.

The long-range quantities depend on the $k$-set far beyond the
verification tolerances (Fig.~\ref{fig:split}b). At 12.5\,\%, $\delta N_\up$ differs by $0.059\,e$,
$M$ per Zn by $0.118\,\muB$ and the moment of the Cu at $2a$ by $0.028\,\muB$ between the disjoint
sets kA and kB, and the shifted $4\times4\times1$ mesh continues the trend ($\delta N_\up=0.886$,
0.827 and $0.769\,e$), whereas the one-band model had predicted nearly identical values for kA and
kB and an \emph{increase} on the $4\times4\times1$ mesh; the kA--kB difference exceeds its error
estimates by factors of 4--6. Across all three c56 sets the Zn-sphere excess charge, aligned level and
net moment span $0.00119\,e$, 0.0131~eV and $0.235\,\muB$. For the two c112 stars the
corresponding differences are $0.00119\,e$, 0.02369~eV and $0.053\,\muB$. The nearest
Cu moment changes by $0.01131\,\muB$, exceeding the $0.01\,\muB$ criterion.
The spin-up difference of $0.027\,e$ reflects the smearing tails in
Sec.~\ref{sec:res-doping}.

\paragraph*{Follow-up at 126 atoms} After the main series, two matched pairs tested the c126
result at fixed geometry, $U$ and cut-off: the star kC at the reference width, and kA at
$\sigma=0.005$~Ha. Each member started from the density and occupation matrices of its accepted
kA counterpart, the Zn cells without a new fixed-spin search, and used the limits of
Sec.~\ref{sec:certify} with at most 60 joint steps. Table~\ref{tab:followup} compares the
differences with the listed limits. Both continuations start from the same reference pair.
At 5.56\,\% Zn, changing the star at 0.003~Ha changed the net moment by $0.0196\,\muB$
per Zn. All nine differences stayed within their limits. The $-0.000308\,e$
shift in $\Delta q_{\mathrm{Zn}}$ arose mainly from the Cu reference sphere in the twin
(Supplementary Sec.~S7). Increasing the width from 0.003 to 0.005~Ha at
fixed kA changed the moment from $-0.3163$ to $-0.4760\,\muB$ per Zn as the spin-down population
increased by $0.0798\,e$. Over this width interval $\Delta q_{\mathrm{Zn}}$ changed by
$0.00010\,e$ and the aligned Zn--Cu $3d$ band-centre difference by 1.80~meV. The nearly filled Zn shell and the
suppression of the nearest Cu moments persisted, whereas the magnitude of the cell moment
remained sensitive to the occupation broadening. Both the moment and spin-up changes exceed
their limits in this test. At fixed $N$, $\Delta M=2\,\Delta\delta N_\up$ in the units of
Eq.~\eqref{eq:split}. The spin-up limit of $0.02\,e$ therefore corresponds to $0.04\,\muB$,
slightly below the moment limit of $0.05\,\muB$. The same width change shifted the c56
moment by only $0.009\,\muB$ (Supplementary Table~S9).

The width effect is mainly an occupation effect at the sampled star (Sec.~\ref{sec:res-doping}).
Refilling the eigenvalues of the reference solution at the wider width, with $\eF$ adjusted to
conserve $N$, gives 76\,\% of the moment change, and refilling those of the wider-width solution
at the reference width gives 91\,\%. These are two reference choices, not a unique separation. In
real space, 70\,\% of the change lies in the Cu spheres, 25\,\% in the in-plane O spheres and
0.3\,\% in the Zn sphere. Every Cu keeps its spin direction. Neither continuation combines
kC with the wider width. Together they test the persistence of one state and leave the
ground state, the zero-width limit and the dilution trend open.

\subsection{Physical picture}
\label{sec:discussion-zn}

The one-Zn reference calculations support a nearly filled Zn $3d$ shell with a small
sphere moment. This motivates treating Zn as a vacancy in the spin sector of the one-band
model (Sec.~\ref{sec:kpoints}). The aligned level separation of 0.94--1.11~eV applies
only to this reference series. The three-Zn comparison gives 0.867~eV, and the
c28 interaction scan shows strong $U$ dependence. Zn reduces the nearest Cu moments
in the reference series. The magnitude of the reduction varies from about 0.03 to
$0.17\,\muB$ and is largest at 6.25\,\%. Changes beyond the first shell follow the cell
moment, which is sensitive to sampling and smearing. The sphere charge difference
depends on the integration radius and compares pseudopotentials with different valence electron
counts; the formal oxidation state and the charge assigned by partitioning the density are distinct
quantities~\cite{Walsh2018}.

The cited experiments probe different quantities. NMR in hole-doped cuprates detects
staggered moments around Zn in a paramagnetic state~\cite{Alloul1991,Mahajan1994}.
Our calculation gives a static change in ordered moments in an AFM reference state.
Quantitative comparison with ECCO muon measurements~\cite{Risdiana2018} would require
muon stopping sites and a model of the local fields and their fluctuations.
Susceptibility measurements~\cite{Pratama2022,Pratama2025} yield effective moments
from paramagnetic fits. The tunnelling resonance observed near Zn in superconducting
Bi$_2$Sr$_2$CaCu$_2$O$_{8+\delta}$~\cite{Pan2000} lies outside our normal-state model.

At a single sampled star, a gap in one spin channel can pin the net moment near an
electron-counting value. The c112 and c126 solutions occupy different rungs.
The moment at 5.56\,\% remained negative at a second star ($-0.34\,\muB$) and at the
wider width ($-0.48\,\muB$), where the spin-down population rose by $0.08\,e$.
Equations~\eqref{eq:split}--\eqref{eq:tail} identify the sampled occupations consistent
with this behaviour. Whether the reversal persists under denser sampling or independent
magnetic initialisations remains open. Dilute compositions ($y\le0.75$\,\%, at least
938 atoms per Zn) lie beyond the estimated single-node capacity (Sec.~\ref{sec:extrap}).
A dilute embedding model could use the nearly filled Zn shell as a constraint,
allowing for the sensitivity of the aligned level and magnetic response.

\section{Discussion}
\label{sec:discussion}

\subsection{What limits a single node}

Table~\ref{tab:verdict} summarises the four aspects of Sec.~\ref{sec:context}. With the original
routine, the c112 calculations did not keep the memory reserve. Free physical memory fell to 0.1~GiB and page-file
use reached 3.0~GiB (Supplementary Sec.~S4). The revised interpolation reduced the peak
in a matched first-step repeat. A c112 job with two stars ($\nks=4$) would have an
estimated peak of 51~GiB and cost about two days at 0.6~h per step.

Across the eleven matched pairs, accepted Zn runs took 1.12--37.09~h and their twins
0.82--12.95~h. Different starting states and restart histories preclude a direct comparison
of step counts. Every individual calculation stayed within the two-day limit. The 28--112-atom series took 14.2 days
and the 126-atom calculations 7.6 days. In the first series,
stalls, a residual floor, a diverging verification and recovery trials took 76~h, or 28\,\% of
machine time. The c126 Zn cell required 111~h of recovery work, 80\,\% of the machine time at this size.
Of 409.4 machine hours in total, 200.6 were spent in accepted runs including launch and setup
(Supplementary Fig.~S2 and Table~S5). Four subsequent calculations at 126 atoms
(Sec.~\ref{sec:res-technical}) added 17.7~h including analysis, counted separately.

All 23 accepted main-series calculations and four follow-ups passed unrestricted restarts at
their assigned limits. Automatic criteria detected several failures, but some plateaux
were found only by inspecting the output. We chose the recovery strategies, including changes of
starting state and solver settings. Every accepted calculation is therefore verified, whereas recovery was only
partly automatic (Supplementary Table~S7).

\paragraph*{Sensitivity to size and sampling} The change of sign in $M$ between 112 and 126 atoms
coincides with a change in the sampled spin population.
At fixed geometry, a second c126 star preserved the sign of $M$ and the local response, but the
two stars share one coordinate and the starting state, and the wider width changed the magnitude
of $M$ by 50\,\%. Establishing a dilution trend would also require systematic sampling and a
comparison of magnetic branches.

\begin{table*}[t]
\caption{Memory, time, self-consistency and numerical sensitivity of the four supercells
on the 64~GB node. The 126-atom column includes the follow-up pairs of Sec.~\ref{sec:res-technical}.}
\label{tab:verdict}
\scriptsize
\centering
\setlength{\tabcolsep}{4pt}\begin{tabular}{p{1.6cm}p{2.7cm}p{2.0cm}p{2.6cm}p{3.85cm}p{3.85cm}}
\toprule
\raggedright Aspect & \raggedright Measure and limit & \raggedright 25\,\% (28 atoms) & \raggedright 12.5\,\% (56 atoms) & \raggedright 6.25\,\% (112 atoms) & \raggedright 5.56\,\% (126 atoms) \tabularnewline
\midrule
\raggedright Memory & \raggedright First-step peak; 5~GiB free without paging & \raggedright 7--37~GiB peaks, reserve kept & \raggedright 11--34~GiB peaks, reserve kept & \raggedright Reserve not kept with the original routine; 27.9~GiB in the revised first-step test & \raggedright 34.5--39.4~GiB peaks, reserve kept at recorded steps; follow-ups 30.7--32.0~GiB \tabularnewline
\raggedright Time per run & \raggedright At most 48~h per calculation & $\le8.1$~h & $\le25.1$~h & $\le37.1$~h & \raggedright $\le13$~h, FSM runs $\le30$~h \tabularnewline
\raggedright Total time & \raggedright Duration; machine time on recovery & \multicolumn{4}{p{12.9cm}}{\raggedright 28--112 atoms: 14.2 days, 28\,\% of machine time on recovery. 126 atoms: 7.6 days, 80\,\% on recovery.} \tabularnewline
\raggedright Verification & \raggedright Unrestricted restart at assigned limits & \multicolumn{4}{p{12.9cm}}{\raggedright Passed by every accepted calculation, including the follow-ups. The first c126 Zn attempt failed and was refined.} \tabularnewline
\raggedright Recovery & \raggedright Automatic detection and checkpoint recovery & \multicolumn{4}{p{12.9cm}}{\raggedright Partly automatic. Some failures required inspection of the output, a different starting state or a change of solver settings.} \tabularnewline
\raggedright Local quantities & \raggedright $\Delta q_{\mathrm{Zn}}$ and aligned level & \raggedright Sampling and cut-off tested & \raggedright Three sets and width tested & \raggedright Two stars tested, no cut-off or width scan & \raggedright Star and width changes separately within limits, no cut-off scan \tabularnewline
\raggedright Net moment & \raggedright Change with sampling or width; limit $0.05\,\muB$ & \raggedright Stable on tested grids & \raggedright Spread $0.235\,\muB$, above the limit & \raggedright Spread $0.053\,\muB$, above the limit & \raggedright $0.020\,\muB$ between two stars; $0.160\,\muB$ with width, above the limit \tabularnewline
\bottomrule
\end{tabular}
\end{table*}

\subsection{Extrapolation to larger cells}
\label{sec:extrap}

Table~\ref{tab:extrap} applies the measured models, Eqs.~\eqref{eq:tstep} and \eqref{eq:memmodel},
to in-plane supercells with $\det\mathsf{M}=8$, 9, 10, 12 and 16 at the minimum sampling $\nks=2$,
with $\tau\propto N^{2.75}$ and 80 steps per Zn cell. Memory budgets keep 15~GiB for the operating
system and the reserve. The conservative nominal 64~GB scenario uses decimal units
(59.6~GiB), whereas the test machine reported 63.8~GiB usable. Table~\ref{tab:extrap}
uses quadratic scaling for $u$. At c126 this gives 1.41~GiB and a projected 68~GiB
with the original routine, compared with 67~GiB using the 1.397~GiB block in Table~\ref{tab:cells}.
With the original routine, a 64~GB machine accepts about 100 atoms by the
peak model $u(9\nks+30)$, and the 112-atom cell is already beyond it. With the revised routine,
$P\simeq u(9\nks+10)$, the limit moves to about 135 atoms on 64~GB, 175 on 96~GB and 205 on 128~GB,
for one star, two spin blocks and 40~Ha. The 64~GB projection leaves 44.6~GiB for the job.
The largest verified cell contained 126 atoms. The projected time for a Zn cell is about two days at 140 atoms and
a week at 224 atoms (3.1\,\%), so beyond about 140 atoms single-node work no longer meets the two-day limit
even with sufficient memory.

\begin{table}[t]
\caption{Projected requirements for one star ($\nks=2$). Block size $u$, peak $P$
and working set $W$ are in GiB. The original and revised peaks are $u(9\nks+30)$
and $u(9\nks+10)$, with $W=7\nks u$. Times assume $\tau\propto N^{2.75}$ and 80
steps per Zn cell. RAM is the smallest listed physical capacity covering the peak
plus 15~GiB for the system and reserve ($1~\mathrm{GB}=10^9$~B).}
\label{tab:extrap}
\footnotesize
\centering
\setlength{\tabcolsep}{3.5pt}\resizebox{\columnwidth}{!}{\begin{tabular}{rcrrrrrrrr}
\toprule
 & & & \multicolumn{2}{c}{$P$} & & & & \multicolumn{2}{c}{RAM (GB)} \\
$N$ & $c$ (\%) & $u$ & original & revised & $W$ & step (h) & run (d) & original & revised \\
\midrule
112 & 6.25 & 1.11 & 53 & 31 & 16 & 0.31 & 1.0 & 96$^{*}$ & 64 \\
126 & 5.56 & 1.41 & 68 & 39 & 20 & 0.43 & 1.4 & 96 & 64$^{\dagger}$ \\
140 & 5.00 & 1.74 & 84 & 49 & 24 & 0.58 & 1.9 & 128 & 96 \\
168 & 4.17 & 2.50 & 120 & 70 & 35 & 0.95 & 3.2 & 192 & 96 \\
224 & 3.13 & 4.45 & 214 & 125 & 62 & 2.10 & 7.0 & 256 & 192 \\
\bottomrule
\end{tabular}}
\raggedright\footnotesize $^{*}$The original c112 run on 64~GB used a page file and
missed the physical reserve. The model requires $53+15=68$~GiB (about 73~GB).
$^{\dagger}$Measured c126 peaks were 34.5--39.4~GiB in the main series and
30.7--32.0~GiB in the follow-ups. Main-series steps averaged 0.35~h for Zn.
\end{table}

\subsection{Transferability and recommendations}
\label{sec:transfer}

The exact temporary cost in Eq.~\eqref{eq:buffer} applies to implementations that
stage all bands together on a shared FFT grid. With few $k$-points this transient
can dominate the peak. The geometric estimate in Eq.~\eqref{eq:ratio} gives its
scale, while the actual dimensions determine the allocation. Stage-wise profiling
also identified temporary storage on GPUs in the work of Gao \emph{et al.}~\cite{Gao2026}.
The orbital block provides a common unit for comparison. The coefficients $\alpha$
and $\beta$ depend on implementation and hardware and require recalibration.

Restarting in the original equations provides a check after non-standard mixing,
symmetry projection or constraints. Our fixed-spin procedure requires access to both
spin Fermi levels and to eigenvalues for refilling at a common Fermi level.
The integer branches of Eq.~\eqref{eq:ladder} use the one-Zn counting assumptions in
Sec.~\ref{sec:observables}. Applying Eq.~\eqref{eq:tail} elsewhere requires checking
the relevant band multiplicities and the distances of other levels from $\eF$.
For plane-wave DFT+$U$ calculations of large magnetic cells we recommend the following
practices; the coefficients in item~1 apply to DFTK.
\begin{enumerate}
\item \emph{Measure the first step of the largest calculation before committing to a series}, and budget
  memory as $P\simeq u(9\nks+10)$ with $u=16\Nb\NPW$ bytes, or $u(9\nks+30)$ with the original routine.
\item \emph{Look for temporary arrays of size $\NFFT\Nb$} in the code paths of the first step.
\item \emph{Check each candidate solution} by an ordinary restart and bound the occupation
change. If the check fails, use $\tau_{\mathrm{v}}/A_\rho$ as a provisional scale
  for a tighter density tolerance. Repeat the unrestricted check after refinement.
\item \emph{Budget for recovery.} Mix occupations with the density,
  project reference states onto known symmetries, checkpoint the mixed iterate, monitor for
  stalls, continue difficult cells from converged states of the same cell and, when none exists,
  consider fixed-spin initialisation followed by unrestricted refinement.
\item \emph{Make long runs restartable} with atomic result files and checkpoints that survive
  a system restart, and benchmark thread placement before production (Supplementary Sec.~S2).
\end{enumerate}

\subsection{Limitations}

The assessment covers one machine, operating system and physical system. We used several
revisions of a fork based on DFTK~0.8.2 (see Data availability). Linux,
the rated memory clock and other thread counts at 112 and 126 atoms were not tested, no cluster run
of the same jobs was made for comparison, and run-to-run variation of the time per step was not
measured systematically. The initial occupations, symmetry and mixing can affect which DFT+$U$
solution is reached~\cite{Meredig2010,AllenWatson2014,Ponet2024}, and for c126 Zn no state on
another rung of the moment ladder was converged for comparison; the follow-up calculations
continued from the accepted state and test its persistence only. The magnetic preconditioner of
Barat \emph{et al.}~\cite{Barat2026} was compared with the default only in a three-step trial on a
56-atom Zn cell, where it gave similar residuals at 62\,\% more time per step, and was not tested
on the stalled 126-atom cell (Supplementary Sec.~S5). The functional changes the
calculated Cu moment of La$_2$CuO$_4$ and whether the parent compound is
insulating~\cite{Pokharel2022}. Our model uses fixed atomic positions without relaxation around
Zn, an ideal oxygen sublattice, a uniform background in place of the Ce ions, Eu~$4f$ electrons in
the core, collinear spins and a fixed $U$~\cite{Cococcioni2005}. Its reference Gaussian width is
$81.6$~meV, and the 126-atom cell moment changed by 50\,\% at 136~meV. The supercells dilute Zn
only within the plane.

\section{Conclusions}
\label{sec:conclusion}

Dense staging during orbital initialisation required the equivalent
of 21--25 orbital blocks on our 40~Ha grids. Both revised paths preserved the
orbital subspace and reduced allocation by about four fifths in small isolated tests.
Direct copying between spin channels with
identical mappings reduced first-step peak resident memory from 44.6 to 27.9~GiB in a
matched 112-atom test. With the revised code the 126-atom runs fitted on a 64~GB node, peaking at 34.5--39.4~GiB in the main series and 30.7--32.0~GiB
in the follow-ups. The corresponding 67~GiB peak with the original interpolation is a
prediction. For one star at 40~Ha, a 44.6~GiB job budget gives a planning estimate of about
135 atoms with the revised code. Under this memory ceiling we completed 11 matched
Zn and reference pairs and one reproducibility test, and two follow-up pairs at 126 atoms added four
verified calculations.

The fixed-spin search supplied an initial state for unconstrained refinement after reaching
its point limit. Inner-solve accuracy, iteration allowance and mixing history changed
together. To first order, the Jacobian of a common SCF map relates the final raw
residual to the first restart residual. For the 126-atom Zn cell the density gain
was about 19 on two attempts. The unrestricted restart passed after both joint limits
were tightened to $10^{-7}$. Recovery work took about 111 of the 139 machine hours spent on the
main-series 126-atom calculations.

In the one-Zn reference cells, the projected Zn $3d$ occupation remained close to 9.91. Zn reduced the
moments of the nearest Cu, a local fingerprint that could constrain embedding or model calculations
at dilute concentrations. Sampling
changed the aligned level by up to 0.0131~eV at 56 atoms and 0.0237~eV at 112 atoms, and the
net moments by 0.235 and $0.053\,\muB$ per Zn, respectively. At 126 atoms, a second star changed
the aligned level by 3.22~meV and the moment by $0.020\,\muB$ per Zn. Raising the Gaussian width
from 0.003 to 0.005~Ha changed the moment by $0.160\,\muB$, the Zn-sphere excess
charge by $0.0001\,e$ and the aligned level by 1.8~meV. The reversal of the cell moment between
112 and 126 atoms coincided with a change of nearly one electron in the sampled
spin-down population. The local Zn response persisted over the tested perturbations.
Inferring a dilution trend requires denser sampling and independent comparisons of
magnetic branches at each concentration.

\section*{CRediT authorship contribution statement}
\textbf{Muhammad Arief Mulyana:} Conceptualization, Methodology, Software, Validation, Formal analysis, Investigation, Data curation, Visualization, Writing -- original draft, Writing -- review and editing.
\textbf{Daffa Syafiq Shiddiq:} Conceptualization, Investigation, Writing -- review and editing.
\textbf{Budi Adiperdana:} Conceptualization, Resources, Supervision, Writing -- review and editing.
\textbf{Risdiana:} Conceptualization, Project administration, Supervision, Writing -- review and editing.

\section*{Declaration of competing interest}
The authors declare that they have no known competing financial interests or personal relationships that could have appeared to influence the work reported in this paper.

\section*{Funding}
This research did not receive any specific grant from funding agencies in the public, commercial, or not-for-profit sectors.

\section*{Data availability}
The modified DFTK code used in this work is available on GitHub~\cite{DFTKfork}. The
\href{https://github.com/JuliaMolSim/DFTK.jl/blob/v0.8.2/src/interpolation.jl#L86-L104}{original}
and \href{https://github.com/physarief78/DFTK.jl/blob/d4fc61858ba1d1112a317bd8de85d01996978c99/src/interpolation.jl#L96-L139}{revised}
versions of the orbital initialisation can be compared there. The input files, output logs,
analysis scripts, starting densities, orbital-transfer benchmark and figure data that support the
findings of this study are openly available in
\href{https://doi.org/10.5281/zenodo.25518788}{Zenodo}~\cite{Mulyana2026zenodo} and on
\href{https://github.com/physarief78/ecco-zn-dftk-desktop/tree/v1.2.0}{GitHub}. The Kohn--Sham
orbitals are not included because of their size (about 60~GB).

\appendix
\section{Supplementary data}
\label{app:supp}
The Supplementary Material, provided as an ancillary file (Secs.~S1--S7), gives the solver settings, core code, cost and memory
measurements, the orbital-transfer benchmark, recovery details, parameter tests and the follow-up
calculations at 126 atoms.

\section*{Declaration of generative AI and AI-assisted technologies in the manuscript preparation process}
During the preparation of this work the authors used Google Gemini 4 Carbon, Anthropic Claude
Opus 5.5 and OpenAI Codex (GPT-6.3 Astra). Their use in code development and data analysis is
described in Sec.~\ref{sec:physics-code}. After using these tools, the authors reviewed and edited
the content as needed and take full responsibility for the content of the published article. For
the manuscript, the authors used OpenAI Codex (GPT-6.3 Astra) for language editing,
technical review and reference checks.
\renewcommand{\bibfont}{\footnotesize}
\setlength{\bibsep}{1.4pt plus 0.2pt minus 0.2pt}
\bibliographystyle{elsarticle-num}
\bibliography{references}

\end{document}